\documentclass[aps,pre,reprint,nofootinbib,nobibnotes,longbibliography]{revtex4-2}
\usepackage{amsmath}
\usepackage{amssymb}
\usepackage{amsthm}
\usepackage{graphicx}
\usepackage{dcolumn}
\usepackage{bm}
\usepackage{xcolor}
\usepackage{dsfont}
\usepackage{comment}
\usepackage{float}
\usepackage{tikz}
\usepackage{etoolbox}
\usepackage[caption=false]{subfig}
\usetikzlibrary{arrows.meta,positioning,shapes.geometric}
\newtheorem{theorem}{Theorem}
\newtheorem{lemma}{Lemma}

\newtheorem{example}{Example}

\usepackage{tikz}
\usepackage{enumitem}
\usetikzlibrary{arrows.meta,calc}
\usetikzlibrary{arrows.meta,decorations.pathreplacing}
\usepackage{pgfplots}
\usepgfplotslibrary{groupplots,fillbetween}
\usetikzlibrary{arrows.meta,calc}
\pgfplotsset{compat=1.18}
\definecolor{lowcolor}{RGB}{38,109,153}
\definecolor{highcolor}{RGB}{190,76,42}
\definecolor{ink}{RGB}{35,41,46}
\definecolor{soft}{RGB}{224,235,241}

\newcommand{\HCM}{\mathcal{H}^M}
\newcommand{\HCMF}{\mathbb{H}^M}
\newcommand{\Ginfty}{\mathcal{H}^{\rm CM}}
\newcommand{\Ifinal}{i^{\rm final}}
\newcommand{\thetafinal}{\theta^{\rm final}}

\newcommand{\UNbody}{U_{N}}

\newcommand{\FNbody}{F_{N}}

\newcommand{\lambdaCPT}{\lambda_{{\rm PT}}}
\newcommand{\lambdaCGC}{\lambda_{{\rm GC}}}
\newcommand{\SRN}{[S^{\rm CM}]}
\newcommand{\SR}{\SRN}
\newcommand{\fRN}{\bigl[I^{\rm CM}\bigr]}

\newcommand{\Izero}{i^{0}}
\newcommand{\Ifull}{\Izero_{f}}
\newcommand{\SBd}{[S_{B_d}^{\rm CM}]}

\begin{document}
	
\title{Exact analysis of phase transitions in the susceptible-infected model on random hypernetworks}
	
	\author{Gadi Fibich}
	\email{fibich@tau.ac.il}
	\affiliation{Department of Applied Mathematics, Tel Aviv University, Tel Aviv, Israel}
	
	\author{Guy Rothmann}
	\email{guy86222@gmail.com}
	\affiliation{Department of Applied Mathematics, Tel Aviv University, Tel Aviv, Israel}
	
	\date{\today}

\begin{abstract}
We derive an exact expression for the expected infection level in the Susceptible-Infected (SI) model on infinite configuration-model networks and hypernetworks with $N$-body interactions. This is achieved by reducing the stochastic dynamics to a first-order autonomous ordinary differential equation. We derive necessary and sufficient conditions for the final infection level to undergo a phase transition as a function of the initial infection level. Whereas on networks a phase transition can occur only at zero initial infection level, on hypernetworks one or more phase transitions can occur at positive initial infection levels. We identify five distinct steady-state scenarios on hypernetworks with at most one phase transition, compared with three scenarios on networks. For Erd\H{o}s--R\'enyi and negative-binomial hypernetworks, we obtain explicit phase transition thresholds, which are strictly larger than the corresponding giant component thresholds. Thus, unlike on networks, the existence of a giant component is a necessary but not sufficient condition for a phase transition. We further show that structural randomness can slow down spreading on hypernetworks and establish a universal asymptotic expression for the critical initial infection level in the large-hyperdegree regime.
\end{abstract}

	\maketitle

\section{Introduction}

Spreading models on complex networks have been used to understand how diseases and information propagate through populations~\cite{keeling2005networks,pastor2001epidemic}. Traditional models represent interactions as pairwise contacts between individuals, neglecting the fact that many real-world interactions involve groups larger than two, such as meetings, social gatherings, or co-authorship networks~\cite{battiston2020networks}. In recent years, there has been growing interest in modeling higher-order interactions using hypergraphs and simplicial complexes, which can capture multi-body interactions~\cite{petri2018simplicial,bick2021higher}.

The Susceptible-Infected-Susceptible (SIS) and Susceptible-Infected-Recovered (SIR) models on networks with pairwise interactions can exhibit phase transitions associated with critical infection and recovery rates~\cite{pastor2015epidemic,moreno2002epidemic}. Higher-order interactions in these models can lead to critical phenomena that are absent in their pairwise counterparts~\cite{iacopini2019simplicial,arruda2020social,PhysRevLett.132.087401}.

In contrast, the Susceptible-Infected (SI) model has simpler spreading dynamics, since it allows only a single unidirectional transition. On connected networks with pairwise interactions, infection can spread from a single initially infected node to the entire network. For example, in~\cite{Fibich2026UnidirectionalSpreading}, the authors obtained an exact expression, in the large-network limit, for the expected infection level as a function of time on $d$-regular networks, showing that the entire population eventually becomes infected for any positive initial infection level.

Higher-order interactions can fundamentally change this picture. In the SI model on $N$-body hypernetworks considered here, infection through a hyperedge requires that $N-1$ of its nodes are already infected. Therefore, even though infected nodes never recover, the infection may fail to propagate throughout the hypernetwork when the initial infection level is too small. Indeed, in~\cite{GadiGuyPaper}, it was shown that the SI model on regular hypernetworks can undergo a phase transition at a positive initial infection level. This raises several questions: Under what conditions do such phase transitions occur in random hypernetworks? How do they depend on the hyperdegree distribution? Is the existence of a giant component sufficient for a phase transition, as it is on networks? Can higher-order interactions give rise to multiple phase transitions?

We address these questions for random $N$-body hypernetworks generated by the configuration model. The random hypernetwork is specified by its hyperdegree distribution, or equivalently by its probability generating function. Each hyperedge is interpreted symmetrically, so that any of its $N$ nodes can be infected by the other $N-1$ nodes. Thus, the case $N=2$ recovers the classical SI model on configuration-model networks.

Most studies of contagion dynamics on higher-order networks have focused on the SIS and SIR models. For a recent review, see~\cite{RWArrudaAletaMoreno2024}.
In particular, St-Onge et al.~\cite{RWStOnge2022} used approximate master  equations to study the  SIS model on hypergraphs and investigate how heterogeneity in hyperdegrees and hyperedge sizes affects continuous and discontinuous phase transitions, bistability, and seeding strategies. More recently, Malizia et al.~\cite{RWMalizia2025} developed a group-based compartmental framework for SIR contagion, showing how hyperdegree heterogeneity and overlap between hyperedges of different orders affect explosive spreading.

A distinguishing feature of our analysis is that, unlike mean-field approaches, it is exact in the large-network limit. We achieve this by reducing the stochastic dynamics to a single first-order autonomous ordinary differential equation. This exact reduction enables us to derive necessary and sufficient conditions for phase transitions, characterize the possible steady-state scenarios, and identify the fundamental differences between spreading with pairwise and higher-order interactions.

The paper is organized as follows. In Section~\ref{sec:model}, we formulate the SI model on configuration-model hypernetworks. In Section~\ref{sec:reduction}, we derive the exact reduction and characterize the steady-state behavior. In Section~\ref{sec:multiple-PT}, we demonstrate that hypernetworks can exhibit multiple phase transitions. In Section~\ref{sec:Examples}, we apply the general theory to several canonical random hypernetworks. In Section~\ref{sec:network_vs_hypernetwork}, we compare the spreading dynamics on networks and hypernetworks. In Section~\ref{sec:random_vs_deterministic}, we investigate the effect of structural randomness on spreading. In Section~\ref{sec:large_hyperdegree}, we establish universal asymptotic behavior in the large-hyperdegree regime. Section~\ref{sec:conclusion} concludes the paper.

	\section{SI model on configuration model $N$-body hypernetworks}
	\label{sec:model}
	Consider~$M$ individuals, denoted by~$\mathcal{M}:=\{1,\dots,M\}$. Let~$X_j(t)$ denote the state of individual~$j$ at time~$t$:
		\begin{subequations}
		\label{def:model}
	\begin{equation}
		X_j(t)=\begin{cases}
			1, \quad {\rm if}\ j\ {\rm is \ infected \ at\ time}\ t,\\
			0, \quad {\rm if}\ j\ {\rm is \ susceptible \ at\ time}\ t,
		\end{cases}
		\quad j\in \mathcal{M}.
	\end{equation}
	The initial conditions at time~$t=0$ are random:
		\begin{equation}
			\label{eq:general_initial}
			X_j(0)= X_j^0 \in \{0,1\}, \qquad j\in \mathcal{M},
		\end{equation}
		where
		\begin{equation}
			\label{eq:Bass-CM-IC}
			\mathbb{P}(X_j^0=1) =\Izero, \quad
			\mathbb{P}(X_j^0=0) =1-\Izero,
			\qquad
			j \in \mathcal{M},
		\end{equation}
		$ 0\leq\Izero\leq 1$,
		and $\{X_j^0 \}_{j \in \mathcal{M}}$ are independent.
		The nodes belong to an $N$-body hypergraph, where every undirected hyperedge links $N$ nodes,  and any undirected $N$-body hyperedge can be replaced by $N$ directed hyperedges.
		A directed hyperedge can transmit the infection if its head node is susceptible and  its $N-1$ tail nodes are infected.
		So long as~$j$ is susceptible, its infection rate at time~$t$ is
		\begin{equation}
			\label{eq:eta_j_Nbody}
			\eta_j(t) := \sum_{\boldsymbol{k}\in\binom{\mathcal{M}}{N-1}} q_{\boldsymbol{k} \to j}\, \prod_{k\in\boldsymbol{k}}X_{k}(t),\qquad 			 j \in \mathcal{M},
		\end{equation}
		where $\binom{\mathcal{M}}{N-1}$ denotes the set of all subsets of $\mathcal{M}$ of size $N-1$, and~$q_{\boldsymbol{k} \to j} \geq 0$ is the infection rate of~$j$ due to the set of~$N-1$ nodes~$\boldsymbol{k}$, provided that all nodes in~$\boldsymbol{k}$ are already infected. In addition,~$q_{\boldsymbol{k}\to j}>0$ if  the directed hyperedge~$\boldsymbol{k}\to j$ exists.
		Once~$j$ is infected, it remains so at all later times.	When~$N=2$, the model~\eqref{def:model} reduces to the SI model on networks with pairwise interactions.
	\end{subequations}
			
		The quantity of most interest is the expected infection level at time~$t$ in hypernetwork~$\mathcal{N}$:
		\begin{equation}
			\label{eq:number_to_fraction-general}
			[I](t;\mathcal{N}):=
			\frac{1}{M} \sum_{j=1}^{M} [I_j](t;\mathcal{N}),
		\end{equation}
	where
	$[I_j](t;\mathcal{N}) :=\mathbb{P}(X_j(t;\mathcal{N}) = 1)$ denotes the infection probability of node~$j$.

In this manuscript, we consider the large-network limit of the SI model on a configuration-model (CM) undirected \(N\)-body hypergraph \(\Ginfty\) \cite{Chodrow2020}.
	Denote the limiting hyperdegree distribution by $\{\rho_d\}_{d=0}^{\infty}$, and by
	\begin{equation}
		\label{def:lambda}
		\lambda:=\sum_{d=1}^{\infty}d\,\rho_{d},\qquad \mu_2:=\sum_{d=2}^{\infty}d(d-1)\rho_d
	\end{equation}
 the mean and second factorial moment of the limiting hyperdegree distribution, respectively. We assume that $0<\lambda,\mu_2<\infty$.
	Let $\Psi(\theta)$ denote the \emph{probability generating function}
	\begin{subequations}
		\begin{equation}
			\label{eq:Psi_definition}
			\Psi(\theta):=\sum_{d=0}^{\infty}\rho_d\theta^d.
		\end{equation}
		By~\eqref{def:lambda} and \eqref{eq:Psi_definition}, 
		\begin{equation}
			\label{eq:Psi_properties}
			\Psi'(0)=\rho_1,\,\,\,\, \Psi(1)=1,\,\,\,\,\Psi'(1)=\lambda,\,\,\,\,\Psi''(1)=\mu_{2}.
		\end{equation}
	\end{subequations}

		Consider an undirected $N$-body CM hypergraph~$H$ with node set $\mathcal{M}$. Let~$\boldsymbol{E} = (e_{\boldsymbol{k},j})$ denote its adjacency tensor, 
		and let all hyperedges have weight~$\frac{q}{\lambda}$.
		As $M
		\to\infty$, a GC exists if and only if~\cite{NewmanStrogatzWatts2001}
		\begin{equation}
		\label{GC_cond}
(N-1)\frac{\mu_2}{\lambda}>1.
		\end{equation}
	The corresponding SI hypernetwork, denoted by~$\mathcal{N}(H)$, is
	\begin{subequations}
		\label{eqs:CM-hypernetwork}
		\begin{equation}
			\label{eq:CM-hypernetwork}
			q_{\boldsymbol{k} \to j}:=\frac{q}{\lambda}\,e_{\boldsymbol{k},j},\qquad \boldsymbol{k}\in\binom{\mathcal{M}}{N-1},\qquad j\in\mathcal{M},
		\end{equation}
		where $q>0$.
		By~\eqref{eq:eta_j_Nbody}, the infection rate of node $j$ is 
		\begin{equation}
			\label{lambda_j_random_hypergraph}
			\eta_j(t)=\frac{q}{\lambda}\sum_{\boldsymbol{k}\in\binom{\mathcal{M}}{N-1}}e_{\boldsymbol{k},j}\prod_{k\in\boldsymbol{k}}X_{k}(t).
		\end{equation}
	\end{subequations}
	Denote by \(\HCMF\) the family of all undirected \(N\)-body CM hypergraphs
	with \(M\) nodes, and by \(\HCM\) a uniformly \emph{random} \(N\)-body
	CM hypergraph with \(M\) nodes, taking values in~\(\HCMF\).
The expected infection level in the SI model~(\ref{def:model},\ref{eqs:CM-hypernetwork}) on~$\HCM$  is denoted by
	\begin{equation*}
		\label{eq:HCM}
		\small
		\begin{aligned}
		\bigl[I^{\HCM}\bigr](t)
		:=\mathbb{E}_{\HCM} \bigl[[I(t;\mathcal{N})]\bigr]\hspace{-0.05cm}
		=\hspace{-0.2cm}\sum_{H\in\HCMF}\hspace{-0.15cm}
		\mathbb{P}\Bigl(\HCM=H\Bigr)\bigl[ I \bigr](t;\mathcal{N}(H)).
		\end{aligned}
	\end{equation*}

\section{Exact analysis}
\label{sec:reduction}
The large-network limit of the expected infection level in the SI model~\textup{(\ref{def:model},\ref{eqs:CM-hypernetwork})} on CM hypernetworks is
	\begin{equation}
		\label{eq:fRN}
		\fRN(t):=\lim_{M \to \infty} \bigl[I^{\HCM}\bigr](t).
	\end{equation}
Let $\theta(t;\Izero)$ denote the susceptibility probability of an initially susceptible hyperdegree-one node in an otherwise CM hypernetwork. The expected infection level on networks and hypernetworks can be reduced to a single ODE for~$\theta$:
	\begin{theorem}
		\label{thm:f_hypernetwork}
		Let $N\geq2$.
		Then
		\begin{subequations}
			\label{eqs:f_hypernetwork}
			\begin{equation}
				\label{eq:f_hypernetwork}
				\fRN(t;\Izero)=1-(1-\Izero)\Psi\bigl(\theta(t;\Izero)\bigr),
			\end{equation}
			where $\Psi(\theta)$ is defined in~\eqref{eq:Psi_definition}, $\theta(t;\Izero)$ satisfies 
			\begin{equation}
				\label{theta_ODE}
				\frac{d\theta}{dt}=\frac{q}{\lambda}\FNbody(\theta;\Izero),\qquad \theta(0;\Izero)=1,
			\end{equation}
			and 
			\begin{equation}
				\label{def_F}
				\FNbody(\theta;\Izero):=1-\theta-\biggl(1-(1-\Izero)\,\frac{\Psi'(\theta)}{\lambda}\biggr)^{N-1}.
			\end{equation}
		\end{subequations}
	\end{theorem}
	\begin{proof}
		See Appendix \ref{app:derivation_f_hypernetwork}.
	\end{proof}
{\em Theorem \ref{thm:f_hypernetwork} is exact}, as its derivation does not involve any approximation. Its proof follows the same methodology as in~\cite{Fibich2026UnidirectionalSpreading} for networks. Indeed, when~$N=2$, equations \eqref{eqs:f_hypernetwork} reduce to~\cite[Eq (5)]{Fibich2026UnidirectionalSpreading}.

\subsection{Phase transition and  GC}

Theorem~\ref{thm:f_hypernetwork} provides the exact expected infection level at all times on both networks ($N=2$) and hypernetworks ($N\geq3$). We now focus on the steady-state behavior on hypernetworks. 

The quantity of most interest in epidemiological models is the \textbf{expected final infection level}
	\begin{equation}
		\label{def_Ifinal}
\Ifinal(\Izero):=\lim_{t\to\infty}\fRN(t;\Izero).
	\end{equation}
Since no nodes are ever infected when $\Izero=0$, while all nodes are initially infected when $\Izero=1$, we have
\[
\Ifinal(0)=0,\qquad \Ifinal(1)=1.
\]
For any $0<\Izero<1$, by \eqref{eq:f_hypernetwork},
\begin{equation}
	\label{eq:final_infection_level}
	\Ifinal(\Izero)
	=
	1-(1-\Izero)\Psi\bigl(\thetafinal(\Izero)\bigr),\quad \thetafinal:=\lim_{t\to\infty}\theta(t;\Izero).
\end{equation}
Since $\theta(0;\Izero)=1$ and
\begin{equation}
	\label{dthetadt_at_zero}
	\frac{d\theta}{dt}(0;\Izero)=\frac{q}{\lambda}\FNbody(1;\Izero)=-\frac{q}{\lambda}\bigl(\Izero\bigr)^{N-1}<0,
\end{equation}
the function $\theta(t;\Izero)$ decreases until  reaching the largest equilibrium point of $\FNbody$ below $1$. Since  $\FNbody(1;\Izero)<0$ and
\begin{equation}
	\label{FNbody_0}
\FNbody(0;\Izero):=1-\biggl(1-(1-\Izero)\,\frac{\rho_1}{\lambda}\biggr)^{N-1}\geq0,
\end{equation} 
the function $\FNbody(\theta;\Izero)$ must have an equilibrium point for $\theta\in[0,1)$.
  Hence,
\begin{equation}
	\label{def_theta_final}
	\thetafinal(\Izero)
	=
	\max\bigl\{0\leq\theta < 1 \,\big|\, \FNbody(\theta;\Izero)=0\bigr\}.
\end{equation}

\begin{figure}[H]
	\centering
			\resizebox{0.6\linewidth}{!}{%
\begin{tikzpicture}[
	x=4cm, y=4cm,
	>=Stealth,
	axis/.style={thin, ->},
	curve/.style={red, line width=1.1pt},
	boundary/.style={blue, line width=1.1pt},
	selected/.style={solid},
	unselected/.style={dotted},
	flow/.style={->, thin, shorten >=.6pt}
	]
	
	\newcommand{\phasepanelaxes}[1]{%
		\coordinate (O) at (0,0);
		\coordinate (T) at (0,1);
		\draw[axis] (O) -- (0,1.08) node[above] {$\theta$};
		\draw[axis] (1,0) -- (1.10,0) node[right] {$\Izero$};
		\node[below left] at (O) {$0$};
		\node[left] at (T) {$1$};
		\node[below] at (1,0) {$1$};
		\node[anchor=north east, font=\small] at (1.05,1.03)
		{\textbf{(#1)}};
	}
	
	\newcommand{\phasepanellabels}[1]{%
		\node[below] at (critical |- O) {$\Izero_{#1}$};
		\node[left] at (O |- critical) {$\theta_c$};
	}
	
	\begin{scope}
		\phasepanelaxes{A}
		\draw[thin] (O) -- (1,0);
		
		\coordinate (critical)  at (.66,.74);
		\coordinate (rising)    at (.43,.59);
		\coordinate (lowpeak)   at (.46,.35);
		\coordinate (samelevel) at (.46,.90);
		
		\phasepanellabels{c}
		\node[left] at (O |- lowpeak) {$\theta_1$};
		
		\draw[curve, selected] (1,0)
		.. controls (.92,.03) and (.78,.075) .. (.66,.12)
		coordinate[pos=.50] (upper);
		
		\draw[curve, unselected] (.66,.12)
		.. controls (.55,.16) and (.28,.155) .. (.28,.22)
		.. controls (.28,.27) and (.46,.29)  .. (lowpeak)
		.. controls (.46,.41) and (.23,.42)  .. (.23,.48)
		.. controls (.23,.53) and (.34,.55)  .. (rising)
		.. controls (.52,.63) and (.66,.67)  .. (critical);
		
		\draw[curve, selected] (critical)
		.. controls (.66,.80) and (.55,.86) .. (samelevel)
		.. controls (.3475,.95) and (.17,1) .. (T);
		
		\draw[flow] (upper |- T) -- (upper);
		\draw[flow] (samelevel |- T) -- (samelevel);
		
		\fill[red] (critical) circle[radius=1.8pt];
		\fill[blue] (1,0) circle[radius=1.8pt];
	\end{scope}
	
	\begin{scope}[yshift=-5.6cm]
		\phasepanelaxes{B}
		
		\coordinate (critical)  at (.61,.59);
		\coordinate (rising)    at (.49,.40);
		\coordinate (intercept) at (.25,0);
		
		\phasepanellabels{*}
		\draw[black, dashed, thin] (critical |- O) -- (critical |- T);
		
		\draw[boundary, unselected] (O) -- (critical |- O);
		\draw[boundary, selected] (critical |- O) -- (1,0);
		
		\draw[curve, unselected] (intercept)
		.. controls (.29,.14) and (.41,.29) .. (rising)
		.. controls (.55,.48) and (.61,.52) .. (critical);
		
		\draw[curve, selected] (critical)
		.. controls (.61,.77) and (.31,1) .. (T)
		coordinate[pos=.48] (lower);
		
		\draw[flow] (.77,1) -- (.77,0);
		\draw[flow] (lower |- T) -- (lower);
		
		\fill[red] (critical) circle[radius=1.8pt];
	\end{scope}
	
\end{tikzpicture}
}
	\caption{The equilibrium points $\FNbody(\theta;\Izero)=0$	consist of the function $\Izero=\UNbody(\theta)$ (red) and, for $\rho_1=0$ the  line $\theta=0$ (blue).
		Solid and dotted curves correspond to $\theta=\thetafinal$
		and $\theta<\thetafinal$, respectively, arrows indicate the
		dynamics of $\theta(t;\Izero)$ for fixed $\Izero$.
		The function $\thetafinal(\Izero)$ has a jump discontinuity at $\Izero_c\in(0,1)$ if and only if  $\thetafinal(\Izero_c)=\theta_c$, where $\theta_c$ is a local maximum of $\UNbody(\theta)$ and a global maximum in $[\theta_c,1]$. 
(A)~$\rho_1>0$. Here, $\theta_1$ is a local maximum of $\UNbody(\theta)$ but not a global maximum in~$[\theta_1,1]$.
		(B)~$\rho_1=0$. Here, $\thetafinal(i^0)= 0$ for $i^0_* < \Izero \le 1$.  }
	\label{fig9}
\end{figure}
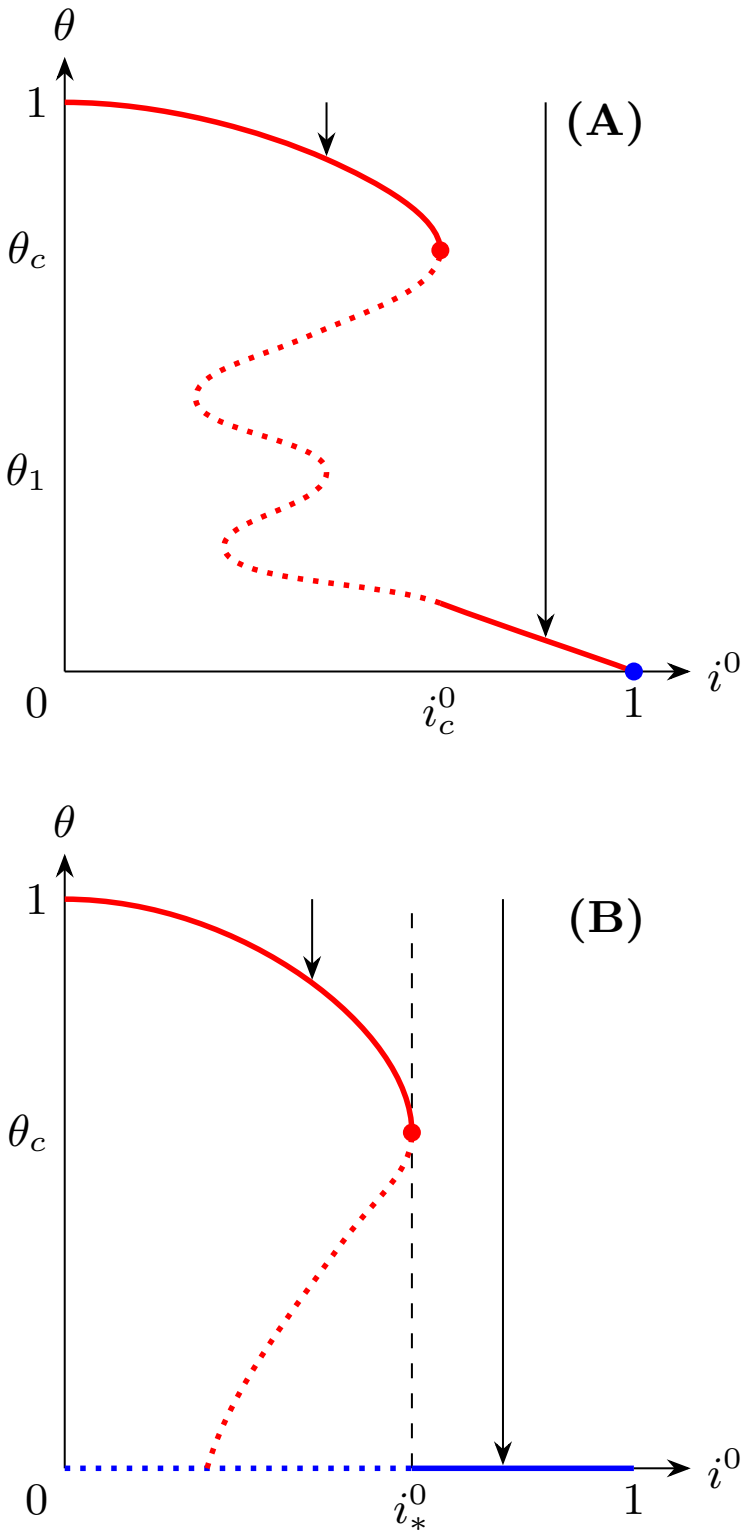

Extracting $\Izero$ from the equilibrium equation  $\FNbody(\thetafinal;\Izero)=0$ gives
\begin{subequations}
	\label{eq_U}
	\begin{equation}
		\label{equilibrium_parameterization}
		\Izero=\UNbody(\thetafinal), \qquad 0<\thetafinal\leq1,
	\end{equation}
	where
	\begin{equation}
		\label{def_U}
		\UNbody(\theta)
		:=
		1-\lambda
		\frac{1-(1-\theta)^{\frac{1}{N-1}}}{\Psi'(\theta)},\qquad 0<\theta\leq1.
	\end{equation}
We extend $\UNbody(\theta)$ to $\theta=0$ by defining 
\begin{equation}
\UNbody(0):=\lim_{\theta\to0^+}\UNbody(\theta).
\end{equation}
\end{subequations}
The function $\UNbody(\theta)$ is continuous and strictly smaller than~1 for $\theta \in (0,1]$, and satisfies $\UNbody(1)=0$ and $\UNbody(1-\varepsilon)>0$ for any $0<\varepsilon\ll1$. Moreover,
\begin{itemize}
	\item If $\rho_1>0$, then $\UNbody(0)=1$. Therefore,
\begin{subequations}
\label{eqs:thetafinal(i^0)}	
\begin{equation}
\label{eq:thetafinal(i^0)A}	
   \thetafinal(\Izero)=\max\UNbody^{-1}(\Izero),  \quad 0\leq\Izero \le 1,
\end{equation}
see Fig.~\ref{fig9}A.  In particular,
\begin{equation}
	\label{eq:thetafinal(i^0)A2}
    \thetafinal(\Izero) >0,  \quad 0\leq\Izero<1.
\end{equation}

	\item If $\rho_1=0$, then $\UNbody(0)=\kappa$, where $\kappa:=1-\frac{\lambda}{2(N-1)\rho_2}<1$ if $\rho_2>0$, and $\kappa:=-\infty$ if $\rho_2=0$. Moreover, by \eqref{FNbody_0}, $\FNbody(0,\Izero)=0$. Therefore,
\begin{equation}
	\label{eq:thetafinal(i^0)B}	
		\thetafinal(\Izero)=
	\begin{cases}
		\max\UNbody^{-1}(\Izero),
		& 0\leq\Izero  \le  i^0_*,\\[6pt]
		0,
		& i^0_*  < \Izero\leq1,
	\end{cases}
\end{equation}
where 
\begin{equation}
	\label{eq:i^0_*}
	i^0_*:=\max_{\theta\in[0,1]}\UNbody(\theta)\in(0,1),
\end{equation}
 see Fig.~\ref{fig9}B. In particular,
\begin{equation}
	\label{eq:thetafinal(i^0)B2}
	\begin{cases}
		\thetafinal(\Izero)>0, & 0\leq\Izero<i^0_*,\\
		\thetafinal(\Izero)=0, & i^0_*<\Izero\leq1.
	\end{cases}
\end{equation}
\end{subequations}

\end{itemize}

In both cases, the function $\thetafinal(\Izero)$ is piecewise continuous in $[0,1]$, continuous at $\Izero=0$ and $\Izero=1$. Moreover, it undergoes a phase transition (jump discontinuity) at some $\Izero_c\in(0,1)$, if and only if there exists $\theta_c\in(0,1)$ such that the following three conditions hold:
\begin{enumerate}[label=C\arabic*., ref=C\arabic*]
	\item \label{C1}
	$\Izero_c=\UNbody(\theta_c)$.
	
	\item \label{C2}
	$\theta_c$ is a local maximum point of $\UNbody(\theta)$.
	
	\item \label{C3}
	$\theta_c$ is a global maximum point of $\UNbody$
	in $[\theta_c,1]$.
\end{enumerate}

	By \eqref{eq:final_infection_level} and the strict monotonicity of
$\Psi$, the functions $\Ifinal(\Izero)$ and $\thetafinal(\Izero)$ have the same
points of continuity and jump discontinuity in $[0,1]$. Consequently,

\begin{lemma}
	\label{lem_sec_R_SI}
	On hypernetworks,
	\begin{enumerate}
		\item $\Ifinal(\Izero)$ is continuous at $\Izero=0$ and $\Izero=1$, and
	\item  it undergoes a phase transition (jump discontinuity) at $\Izero_c\in(0,1)$ if and only if conditions~\textup{\ref{C1}-\ref{C3}} hold.
		\item The existence of a GC is a necessary but not sufficient condition for a phase transition in~$\Ifinal(\Izero)$.
	\end{enumerate}
\end{lemma}
\begin{proof}
	The proof of Part~3 is given in Appendix~\ref{sec_R_SI}.
\end{proof}

\begin{figure}[t]
	\centering
	\resizebox{\columnwidth}{!}{%
	\begin{tikzpicture}[
		vtx/.style={
			circle, draw=black!70, fill=white,
			minimum size=6mm, inner sep=0pt,
			font=\small\boldmath
		},
		infected/.style={
			vtx, fill=red!65, draw=red!60!black
		},
		susc/.style={
			vtx, fill=green!70, draw=black!75
		},
		reached/.style={
			vtx, fill=green!70, draw=black!75,
			thick, minimum size=7mm
		},
		he/.style={
			draw=black!55, fill=black!14,
			fill opacity=0.45, thick
		},
		heSel/.style={
			draw=orange!85!black, fill=orange!35,
			fill opacity=0.45, very thick
		},
		ghostvtx/.style={
			circle, draw=black!22, fill=white,
			minimum size=3.8mm, inner sep=0pt,
			line width=0.4pt
		},
		ghostedge/.style={
			draw=black!20, fill=black!7,
			fill opacity=0.5, line width=0.5pt
		}
		]
		
		\draw[black!55, densely dotted, thick]
		(6,5.5) -- (6,-18.2);
		
		\foreach \xx/\yy/\highinfection/\jinfected/\panelname in {
			0/0/0/0/A_1,
			12/0/1/0/B_1,
			0/-12/0/1/A_2,
			12/-12/1/1/B_2
		}{
			\begin{scope}[shift={(\xx,\yy)}]
				
				\coordinate (j) at (0,0);
				
				\foreach \ang/\pre in {180/p,90/u,0/m,-90/l}{
					\begin{scope}[rotate=\ang]
						\coordinate (\pre1) at (0.95,-0.42);
						\coordinate (\pre2) at (1.95,0.00);
						\coordinate (\pre3) at (2.95,0.42);
					\end{scope}
				}
				
				\foreach \n/\a in {
					p3/160,p3/215,u3/62,u3/128,m3/2,m3/-42,
					l3/-58,l3/-122,p1/105,l1/188,m1/-62,u1/145
				}{
					\begin{scope}[shift={(\n)},rotate=\a]
						\draw[ghostedge]
						(0.92,0) ellipse
						[x radius=1.18,y radius=0.44];
						
						\node[ghostvtx] at (0.76,0.13) {};
						\node[ghostvtx] at (1.48,-0.02) {};
						\node[ghostvtx] at (1.95,-0.18) {};
					\end{scope}
				}
				
				\begin{scope}[rotate=180]
					\ifnum\jinfected=0\relax
					\draw[heSel]
					(1.95,0) ellipse
					[x radius=2.15,y radius=0.82];
					\else
					\draw[he]
					(1.95,0) ellipse
					[x radius=2.15,y radius=0.82];
					\fi
				\end{scope}
				
				\begin{scope}[rotate=-90]
					\draw[he]
					(1.95,0) ellipse
					[x radius=2.15,y radius=0.82];
				\end{scope}
				
				\tikzset{outgoing/.style={he}}
				\ifnum\highinfection=1\relax
				\ifnum\jinfected=1\relax
				\tikzset{outgoing/.style={heSel}}
				\fi
				\fi
				
				\foreach \ang in {90,0}{
					\begin{scope}[rotate=\ang]
						\draw[outgoing]
						(1.95,0) ellipse
						[x radius=2.15,y radius=0.82];
					\end{scope}
				}
				
				\node[infected] at (p1) {$k_3$};
				\node[infected] at (p2) {$k_2$};
				\node[infected] at (p3) {$k_1$};
				
				\ifnum\highinfection=1\relax
				
				\node[infected] at (u1) {};
				\node[infected] at (u2) {};
				\node[susc]     at (u3) {};
				
				\node[susc]     at (m1) {};
				\node[infected] at (m2) {};
				\node[infected] at (m3) {};
				
				\else
				
				\node[susc]     at (u1) {};
				\node[infected] at (u2) {};
				\node[susc]     at (u3) {};
				
				\node[susc]     at (m1) {};
				\node[susc]     at (m2) {};
				\node[susc]     at (m3) {};
				
				\fi
				
				\foreach \n in {l1,l2,l3}{
					\node[susc] at (\n) {};
				}
				
				\ifnum\jinfected=1\relax
				\node[
				reached,
				fill=red!65,
				draw=red!60!black
				] at (j) {$j$};
				\else
				\node[reached] at (j) {$j$};
				\fi
				
				\node[font=\LARGE] at (0,-5.65)
				{$(\mathrm{\panelname})$};
				
			\end{scope}
		}
		
	\end{tikzpicture}%
	}
	
\caption{%
	The susceptible (green) node~\(j\) in $\rm (A_1)$ and $\rm (B_1)$ becomes
	infected through the $4$-body hyperedge (orange) $\{k_1,k_2,k_3,j\}$,
	as shown in $\rm (A_2)$ and $\rm (B_2)$.
	Subsequently, the infection may spread via any of the \emph{other}
	two active hyperedges (orange) containing~\(j\), i.e., provided that $2$ additional
	nodes in that hyperedge are already infected (red).
	$\rm (A_2)$~At low levels of $\Izero$, no further spreading occurs.
	$\rm (B_2)$~At higher levels of $\Izero$, the infection can spread
	to two more nodes via the orange hyperedges.
}
	\label{fig:hyperpath_continuations}
\end{figure}
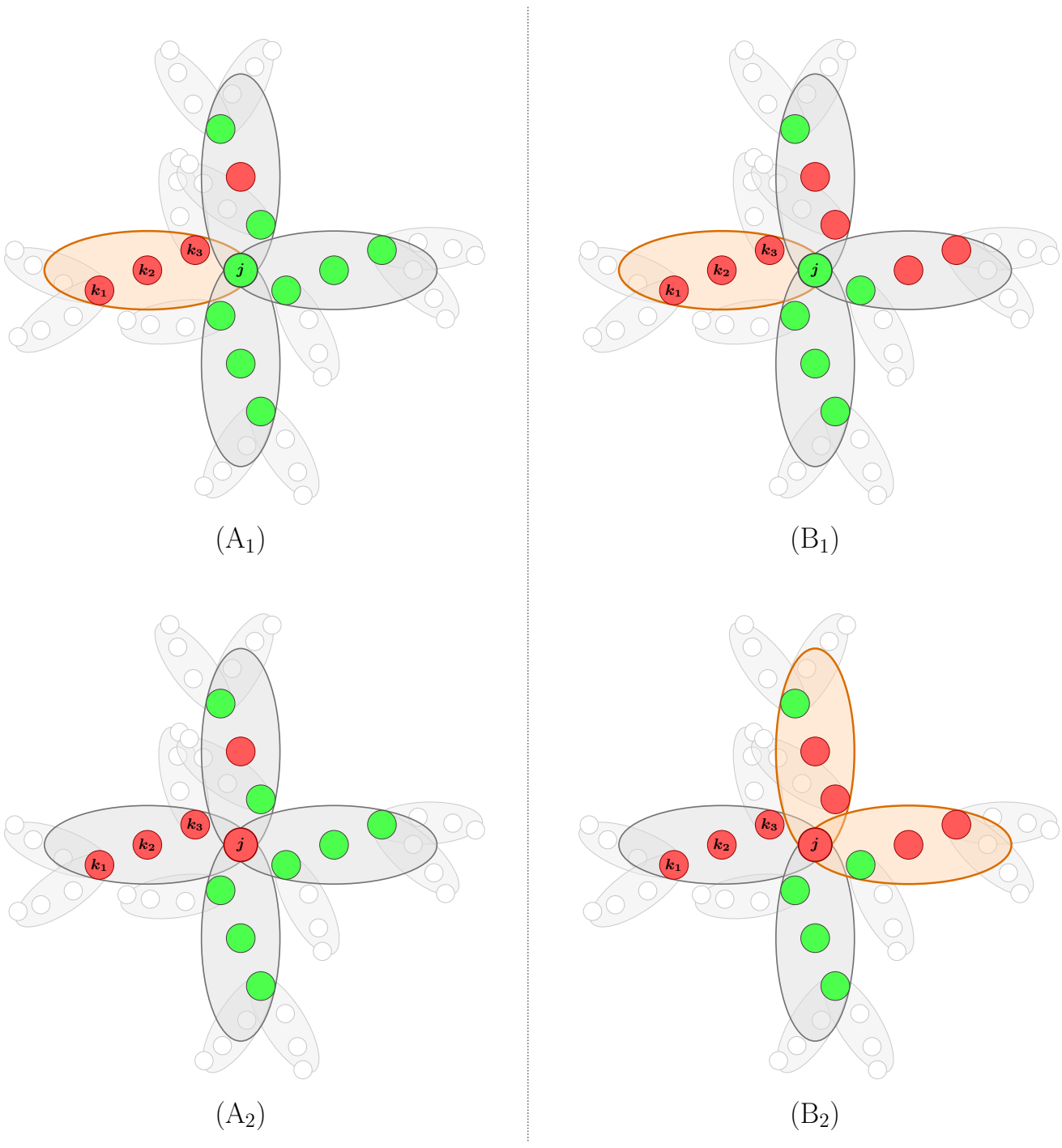

Indeed, a GC exists when a node reached through a hyperedge leads, on average, to more than one additional node through its other hyperedges. Similarly, a phase transition in~$\Ifinal(\Izero)$ occurs when an infection arriving at a node through a hyperedge
generates, on average, more than one further infection event through
additional hyperedges, thereby triggering an explosive chain reaction.
Hence, the existence of a GC is a necessary condition for a phase transition, but it is not a sufficient condition, because at low initial infection levels, not every additional hyperedge necessarily supports spreading;
see Fig.~\ref{fig:hyperpath_continuations}. This is different from networks, where a single infected node in the GC can infect the entire GC (see Section~\ref{sec:network_vs_hypernetwork}).

\subsection{Five steady-state scenarios}

Denote the threshold for full infection as $t\to\infty$ by
\begin{equation}
	\label{def_I_full}
	\Ifull
	:=
	\inf\{0<\Izero\leq1\,\big\vert\,\Ifinal(\Izero)=1\}.
\end{equation}

\begin{lemma}
	\label{monotonicity_theorem}
		On hypernetworks,
\begin{equation}
	\label{eq_I_full}
	\begin{cases}
				\Ifull=1, & \text{if }\,\, \rho_0+\rho_1>0,\\
				0<\Ifull<1, & \text{if }\, \rho_0=\rho_1=0.
	\end{cases}
\end{equation}
Furthermore, $\Ifinal(\Izero)$ is strictly increasing in $[0,\Ifull]$ and is identically one in $(\Ifull,1]$.
\end{lemma}
\begin{proof}
	See Appendix \ref{appendix_monotonicity_theorem}.
\end{proof}

Indeed, when the hypernetwork contains isolated nodes ($\rho_0>0$), these nodes can be infected only at $t=0$. Therefore, full infection is impossible for any $\Izero<1$, and thus $\Ifull=1$. Similarly, when $\rho_1>0$, for any $\Izero<1$, a positive fraction of hyperedges contain at least two initially susceptible hyperdegree-one nodes. Since neither of these nodes can become infected, it follows that $\Ifull=1$.

When \(\rho_0+\rho_1=0\), the hypernetwork has a GC that contains all but a vanishingly small fraction of the nodes~\cite{NewmanStrogatzWatts2001}. Because infection through an \(N\)-body hyperedge requires the presence of \(N-1\) infected nodes, for
	the initial infection to initiate a chain reaction that reaches all nodes in the GC, $\Izero$ should exceed a threshold which is strictly positive yet smaller than one~\cite{GadiGuyPaper}. Hence,~$0<\Ifull<1$.

By Lemmas~\ref{lem_sec_R_SI} and~\ref{monotonicity_theorem}, there are exactly five distinct final expected infection level scenarios when $\Ifinal(\Izero)$ has at most one phase transition point (multiple phase transitions are discussed in Section~\ref{sec:multiple-PT}):
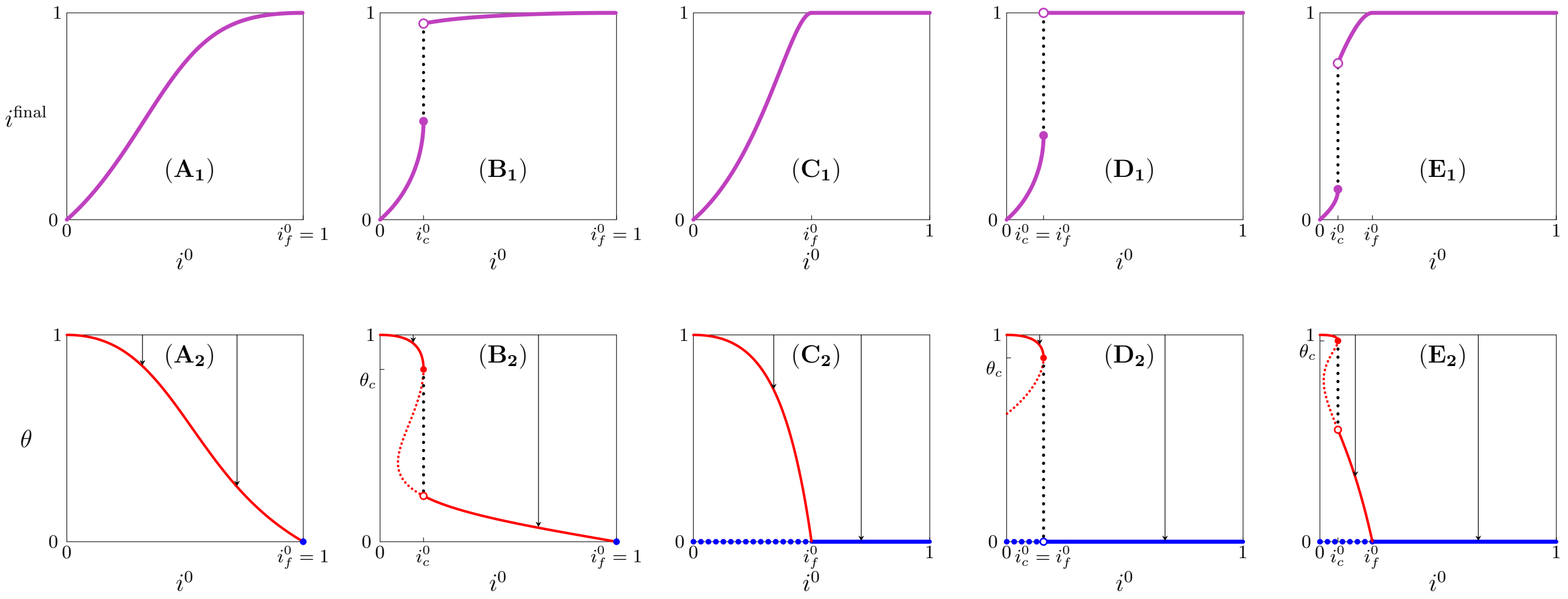
\begin{figure*}
	\centering
\resizebox{0.99\linewidth}{!}{%
\begin{tikzpicture}[
	font=\small, line cap=round,
	frame/.style={black, line width=.3pt},
	infection/.style={draw=infectionOlive, line width=1.9pt},
	positive/.style={red, line width=1.2pt},
	boundary/.style={blue, line width=1.95pt},
	boundary dots/.style={boundary, line width=2.7pt, dash pattern=on 0pt off 3.5pt},
	unselected/.style={dash pattern=on 0pt off 2.1pt},
	jump guide/.style={black, line width=1.5pt, dash pattern=on 0pt off 3.8pt},
	flow/.style={-{Stealth[length=2.5pt,width=2.7pt]}, line width=.35pt,
		shorten >=.4pt},
	tag/.style={anchor=north, inner sep=0pt, font=\large},
	title/.style={inner sep=0pt, font=\large},
	declare function={
		th(\s)=1-\s*\s;
		eqA(\s)=1-1.5*th(\s)/((1+\s)*(.5+th(\s)));
		eqB(\s)=1-10*(1-\s)/(1+9*th(\s)^2);
		eqC(\s)=\s/(1+\s);
		eqD(\s)=1-1/((1+\s)*th(\s));
		eqE(\s)=1-2.8/((1+\s)*(1.8+th(\s)^8));
		psiA(\t)=(\t+\t^2)/2;
		psiB(\t)=(\t+3*\t^3)/4;
		psiC(\t)=\t^2;
		psiD(\t)=\t^3;
		psiE(\t)=.9*\t^2+.1*\t^10;
	}
	]
	\definecolor{infectionOlive}{RGB}{191, 64, 191}
	
	\def\PanelWidth{4cm}
	\def\PanelHeight{3.5cm}
	\def\ColumnPitch{5.30cm}
	\def\RowPitch{5.45cm}
	
	\newcommand{\upperBranch}[2]{%
		\draw[infection] plot[variable=\s,domain=#1:#2,samples=125]
		({eq\panel(\s)},{1-(1-eq\panel(\s))*psi\panel(th(\s))});}
	\newcommand{\lowerBranch}[3][]{%
		\draw[positive,#1] plot[variable=\s,domain=#2:#3,samples=125]
		({eq\panel(\s)},{th(\s)});}
	\newcommand{\upperBoundary}[1]{%
		\draw[infection] ({#1},{1-(1-(#1))*psi\panel(0)}) -- (1,1);}
	\newcommand{\lowerBoundary}[1]{%
		\draw[boundary dots] (0,0) -- ({#1},0);
		\draw[boundary] ({#1},0) -- (1,0);}
	
	\newcommand{\upperJump}[3]{%
		\coordinate (attained) at ({#1},{1-(1-(#1))*psi\panel(#2)});
		\coordinate (rightlimit) at ({#1},{1-(1-(#1))*psi\panel(#3)});
		\draw[jump guide] (attained) -- (rightlimit);
		\fill[infectionOlive] (attained) circle[radius=2.1pt];
		\draw[draw=infectionOlive,fill=white,line width=.8pt]
		(rightlimit) circle[radius=2.1pt];}
	\newcommand{\lowerJump}[4]{%
		\coordinate (attained) at ({#1},{#2});
		\coordinate (rightlimit) at ({#1},{#3});
		\draw[jump guide] (attained) -- (rightlimit);
		\fill[red] (attained) circle[radius=1.6pt];
		\draw[draw=#4,fill=white,line width=.75pt]
		(rightlimit) circle[radius=1.6pt];}
	\newcommand{\foldTick}[1]{%
		\draw[frame] (0,{#1}) -- ++(2pt,0);
		\node[anchor=north east,inner sep=1.5pt] at (0,{#1}) {$\theta_c$};}
	\newcommand{\flowAt}[2]{\draw[flow] ({#1},1) -- ({#1},{#2});}
	
	\newcommand{\initialTick}[2]{%
		\draw[frame] ({#1},0) -- ++(0,2pt);
		\node[anchor=north,inner sep=2pt] at ({#1},0) {$#2$};}
	\newcommand{\panelAxes}[1]{%
		\draw[frame] (0,0) rectangle (1,1);
		\node[left=4pt,inner sep=0pt] at (0,0) {$0$};
		\node[left=2pt,inner sep=0pt] at (0,1) {$1$};
		\node[anchor=north,inner sep=2pt] at (0,0) {$0$};
		\let\tick\initialTick #1
		\node[title,anchor=north,yshift=-14pt] at (.5,0) {$i^0$};}
	
	\newcommand{\scenario}[5]{%
		\def\panel{#1}%
		\begin{scope}[xshift={#2*\ColumnPitch},x=\PanelWidth,y=\PanelHeight]
			\begin{scope}[yshift=\RowPitch]
				\panelAxes{#3}
				\ifnum#2=0
				\node[title,anchor=east,xshift=-9pt] (finalAxisTitle) at (0,.5) {$i^{\rm final}$};
				\fi
				#4
				\node[tag] at (.52,.30) {$\mathbf{(#1_1)}$};
			\end{scope}
			\begin{scope}
				\panelAxes{#3}
				\ifnum#2=0
				\coordinate (lowerAxisMidpoint) at (0,.5);
				\node[title,anchor=center] at (finalAxisTitle.center |- lowerAxisMidpoint) {$\theta$};
				\fi
				#5
				\node[tag] at (.52,.96) {$\mathbf{(#1_2)}$};
			\end{scope}
	\end{scope}}
	
	\def\sFoldB{0.4084880027}
	\def\sLandB{0.8823547853}
	\def\tFoldB{0.8331375516}
	\def\tLandB{0.2214500329}
	\def\cB{0.1837908036}
	\def\sFoldD{0.3333333333}
	\def\sEntryD{0.6180339887}
	\def\cD{0.15625}
	\def\sFoldE{0.1699306794}
	\def\sLandE{0.6771945672}
	\def\tFoldE{0.9711235642}
	\def\tLandE{0.5414075182}
	\def\cE{0.0763136005}
	
	\scenario{A}{0}
	{\tick{1}{i_f^0=1}}
	{\upperBranch{0}{1}}
	{\lowerBranch{0}{1}
		\flowAt{.32}{.84916055} \flowAt{.72}{.26530612}
		\fill[blue] (1,0) circle[radius=1.6pt];}
	
	\scenario{B}{1}
	{\tick{\cB}{i_c^0} \tick{1}{i_f^0=1}}
	{\upperBranch{0}{\sFoldB} \upperBranch{\sLandB}{1}
		\upperJump{\cB}{\tFoldB}{\tLandB}}
	{\foldTick{\tFoldB}
		\lowerBranch{0}{\sFoldB}
		\lowerBranch[unselected]{\sFoldB}{\sLandB}
		\lowerBranch{\sLandB}{1}
		\flowAt{.14}{.95932107} \flowAt{.67}{.06752848}
		\fill[blue] (1,0) circle[radius=1.6pt];
		\lowerJump{\cB}{\tFoldB}{\tLandB}{red}}
	
	\scenario{C}{2}
	{\tick{.5}{i_f^0} \tick{1}{1}}
	{\upperBranch{0}{1} \upperBoundary{.5}}
	{\lowerBoundary{.5} \lowerBranch{0}{1}
		\flowAt{.34}{.73461892} \flowAt{.71}{0}}
	
	\scenario{D}{3}
	{\tick{\cD}{i_c^0=i_f^0} \tick{1}{1}}
	{\upperBranch{0}{\sFoldD} \upperBoundary{\cD}
		\upperJump{\cD}{8/9}{0}}
	{\foldTick{8/9} \lowerBoundary{\cD}
		\lowerBranch[unselected]{\sFoldD}{\sEntryD} \lowerBranch{0}{\sFoldD}
		\flowAt{.14}{.94959323} \flowAt{.67}{0}
		\lowerJump{\cD}{8/9}{0}{blue}}
	
	\scenario{E}{4}
	{\tick{\cE}{i_c^0} \tick{2/9}{i_f^0} \tick{1}{1}}
	{\upperBranch{0}{\sFoldE} \upperBranch{\sLandE}{1}
		\upperBoundary{2/9} \upperJump{\cE}{\tFoldE}{\tLandE}}
	{\foldTick{\tFoldE} \lowerBoundary{2/9}
		\lowerBranch{0}{\sFoldE}
		\lowerBranch[unselected]{\sFoldE}{\sLandE}
		\lowerBranch{\sLandE}{1}
		\flowAt{.15}{.31113973} \flowAt{.67}{0}
		\lowerJump{\cE}{\tFoldE}{\tLandE}{red}}
	
\end{tikzpicture}
}
	\caption{Illustrative examples for the five final expected infection level scenarios in Theorem~\ref{thm:steady_state_scenarios}. Top row: $\Ifinal(\Izero)$. Bottom row:  the corresponding equilibrium points, as in Fig.~\ref{fig9}. In all cases, $N=3$.
		(A)~The function $\Ifinal(\Izero)$ is strictly increasing and continuous on $[0,1]$; full infection is reached only at $\Ifull=1$. Here, $\Psi(\theta)=\frac{1}{2}\theta+\frac{1}{2}\theta^2$.
		(B)~The function $\Ifinal(\Izero)$ is strictly increasing on $[0,1]$, undergoes a phase transition in $(0,1)$, and reaches full infection only at $\Ifull=1$. Here, $\Psi(\theta)=\frac{1}{4}\theta+\frac{3}{4}\theta^3$.
		(C)~The function $\Ifinal(\Izero)$ is continuous on $[0,1]$, strictly increasing on $[0,\Ifull]$, and full infection is reached at $0<\Ifull<1$. Here, $\Psi(\theta)=\theta^2$.		
		(D)~The function $\Ifinal(\Izero)$ is strictly increasing and continuous on $[0,\Ifull]$, undergoes a phase transition at $0<\Ifull<1$, and equals one on $(\Ifull,1]$. Here, $\Psi(\theta)=\theta^3$.
		(E)~The function $\Ifinal(\Izero)$ is strictly increasing on $[0,\Ifull]$, undergoes a phase transition in $(0,\Ifull)$, and reaches full infection at $0<\Ifull<1$. Here, $\Psi(\theta)=\frac{9}{10}\theta^2+\frac{1}{10}\theta^{10}$.}
	\label{Steady_state_scenarios}
\end{figure*}
\begin{theorem}
	\label{thm:steady_state_scenarios}
			On hypernetworks, $\Ifinal(0)=0$ and $\Ifinal(1)=1$. Moreover,
{	\renewcommand{\labelenumi}{\textup{(\Alph{enumi})}}
		\renewcommand{\theenumi}{\textup{(\Alph{enumi})}}
		\begin{enumerate}
\item
If $\rho_0+\rho_1>0$ and Conditions~\ref{C1}-\ref{C3} do not
hold at any $0<\Izero<1$, then $\Ifinal(\Izero)$ is strictly increasing and continuous on
$[0,1]$; see
Fig~\ref{Steady_state_scenarios}A.

\item
If $\rho_0+\rho_1>0$ and Conditions~\ref{C1}-\ref{C3} hold at a unique $\Izero_c \in (0, 1)$, then $\Ifinal(\Izero)$ is strictly increasing and piecewise continuous on
$[0,1]$, and it undergoes a single phase transition at $\Izero_c$; see
Fig~\ref{Steady_state_scenarios}B.
\item
If $\rho_0=\rho_1=0$ and Conditions~\ref{C1}-\ref{C3} do not
hold at any $0<\Izero<1$, then $\Ifinal(\Izero)$ is continuous on $[0,1]$, and for some $\Ifull \in (0, 1)$,  $\Ifinal(\Izero)$ is strictly increasing on $[0,\Ifull]$ and equal to one on
$[\Ifull,1]$; see Fig~\ref{Steady_state_scenarios}C.

\item If $\rho_0=\rho_1=0$, Conditions~\ref{C1}-\ref{C3} hold at a unique $\Izero_c\in(0,1)$, and the global maximum of $\UNbody(\theta)$ on $[0,1]$ is attained at some $\theta\in(0,1)$, then $\Ifinal(\Izero)$ is continuous and strictly increasing on $[0,\Ifull]$ for some $\Ifull\in(0,1)$, undergoes a single phase transition at $\Ifull$, and is equal to one on $(\Ifull,1]$; see Fig.~\ref{Steady_state_scenarios}D.

\item If $\rho_0=\rho_1=0$, Conditions~\ref{C1}-\ref{C3} hold at a unique $\Izero_c\in(0,1)$, and the global maximum of $\UNbody(\theta)$ on $[0,1]$ is attained only at $\theta=0$, then $\Ifinal(\Izero)$ is piecewise continuous and strictly increasing on $[0,\Ifull]$ for some $\Ifull\in(\Izero_c,1)$, undergoes a single phase transition at $\Izero_c$, and is equal to one on $[\Ifull,1]$; see Fig.~\ref{Steady_state_scenarios}E.

			\end{enumerate}
	}
\end{theorem}
\begin{proof}
	See Appendix~\ref{appendix_proof_thm_steady_state_scenarios}.
\end{proof}

\section{Multiple phase transitions}
  \label{sec:multiple-PT}

\begin{figure}
	\centering
	\includegraphics[scale=0.5]{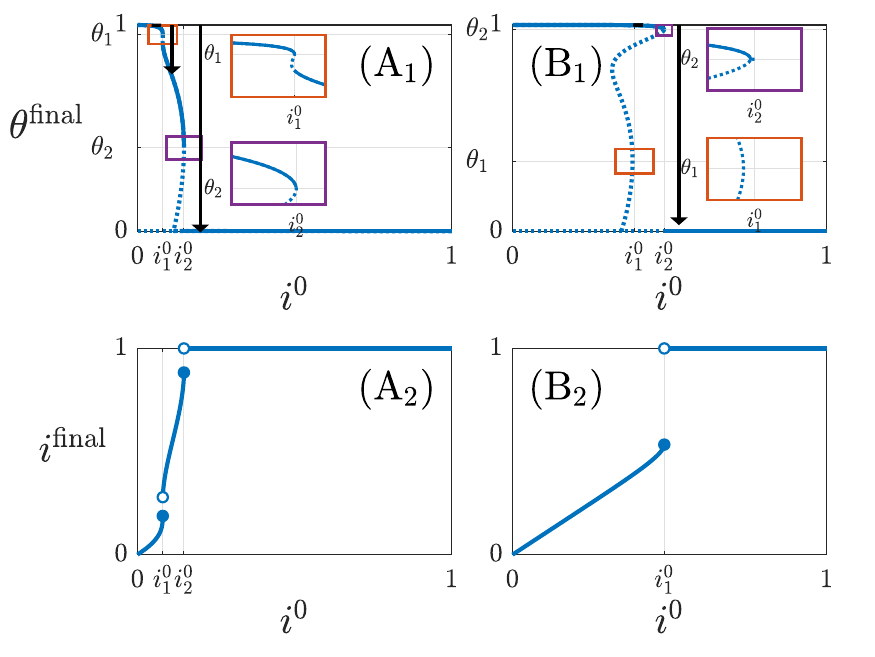}
	\caption{
		($\rm A_1$) Equilibrium points $\FNbody(\theta;\Izero)=0$ when $\theta=\thetafinal$ (solid blue line) and  when $\theta<\thetafinal$ (dotted blue line). Black arrows indicate that $\theta(t;\Izero)$ starts from the initial condition $\theta(0;\Izero)=1$ and ends at $\thetafinal$, see \eqref{def_theta_final}. The insets zoom in on the bifurcation points of \eqref{theta_ODE}. 
		($\rm A_2$)
		Final infection level as a function of $\Izero$ (solid blue line), see \eqref{def_Ifinal}.
		Here, $\Psi$ is given by~\eqref{tri_regular_hypernetwork} and $N=3$. The function $\Ifinal(\Izero)$ undergoes two phase transitions. (B)
		Same for the hypernetwork defined in
		\eqref{eq:two_folds_one_jump_hypernetwork} and $N=8$. The function $\Ifinal(\Izero)$ undergoes a single phase transition.
	}
	\label{Combined_plots}
\end{figure}

If $\UNbody(\theta)$ has several local maximum points, $\Ifinal$ may undergo several phase transitions.
\renewcommand{\theexample}{\Alph{example}}
\setcounter{example}{0}

\begin{example}
	\label{Example1}
	Consider the  CM $3$-body hypernetwork with the hyperdegree distribution
	\begin{equation}
		\label{tri_regular_hypernetwork}
		\rho_d = 0.75\, \mathds{1}_{\{d=2\}}+
		0.21\, \mathds{1}_{\{d=3\}}+
		0.04\, \mathds{1}_{\{d=16\}}.
	\end{equation}
	The function $U_3(\theta)$ has two local maximum points $0<\theta_2<\theta_1<1$, see Fig~\textup{\ref{Combined_plots}}$\rm A_1$. 
	Since $U_3(\theta_1)<U_3(\theta_2)$, both $\theta_1$ and $\theta_2$ are  global maximum points of $U_3(\theta)$ in $[\theta_1,1]$ and $[\theta_2,1]$, respectively. Hence, by Conditions~\ref{C1}-\ref{C3}, the function \(\Ifinal(\Izero)\) has phase transitions both at \(\Izero_1:=U_3(\theta_1)\) and at \(\Izero_2:=U_3(\theta_2)\), see Fig~\textup{\ref{Combined_plots}}$\rm A_2$. 
\end{example}

This example combines features of scenarios~(B) and~(D) in Theorem~\ref{thm:steady_state_scenarios}: the first phase transition occurs before full infection is reached, whereas the second marks the onset of full infection. More generally, multiple phase transitions may arise from repeated occurrences of type~(B), possibly followed by a transition to full infection as in scenario~(D) or~(E).

Not every local maximum of \(\UNbody(\theta)\) gives rise to a phase transition of \(\Ifinal(\Izero)\):
\begin{example}
	\label{Example2}
	Consider the CM $8$-body hypernetwork with the hyperdegree distribution
	\begin{equation}
		\label{eq:two_folds_one_jump_hypernetwork}
		\small
		\rho_d  = 
		0.54 \, \mathds{1}_{\{d=2\}}
		+
		0.27 \,  \mathds{1}_{\{d=3\}}
		+
		0.18 \,  \mathds{1}_{\{d=16\}}
		+
		0.01 \, \mathds{1}_{\{d=17\}}.
	\end{equation} 
	The function \(U_8(\theta)\) has two local maximum points $0<\theta_2<\theta_1<1$, see Fig~\textup{\ref{Combined_plots}}$\rm B_1$.
	Since $U_8(\theta_1)>U_8(\theta_2)$, then $\theta_1$ is a global maximum of $U_8(\theta)$ in $[\theta_1,1]$, but $\theta_2$  is not a global maximum of $U_8(\theta)$ in $[\theta_2,1]$. That is, $\theta_2$ does not satisfy \ref{C3}. Consequently, the function \(\Ifinal(\Izero)\) only undergoes a phase transition at $\Izero_1:=U_8(\theta_1)$, see Fig~\textup{\ref{Combined_plots}}$\rm B_2$.
\end{example}

\section{Canonical random hypernetworks}
\label{sec:Examples}
We now apply the results of Section~\ref{sec:reduction}  to several canonical families of sparse  hypernetworks.
\subsection{Erd\H{o}s--R\'enyi hypernetworks}
\label{sec_ER}
Consider an \(N\)-body hypergraph with \(M\) nodes, where each set of \(N\) distinct nodes forms an \(N\)-body hyperedge independently with probability $p_M:=\frac{\lambda}{\binom{M-1}{N-1}}$.
As \(M\to\infty\), the hyperdegree distribution converges to a Poisson distribution with mean \(\lambda\). Hence, the large-network limit of ER \(N\)-body hypernetworks is given by
\begin{equation}
		\label{ER}
	\rho_d^{\rm ER}:=e^{-\lambda}\frac{\lambda^d}{d!},\qquad d=0,1,\cdots. 	
\end{equation}
\begin{figure}
	\includegraphics[scale=0.335]{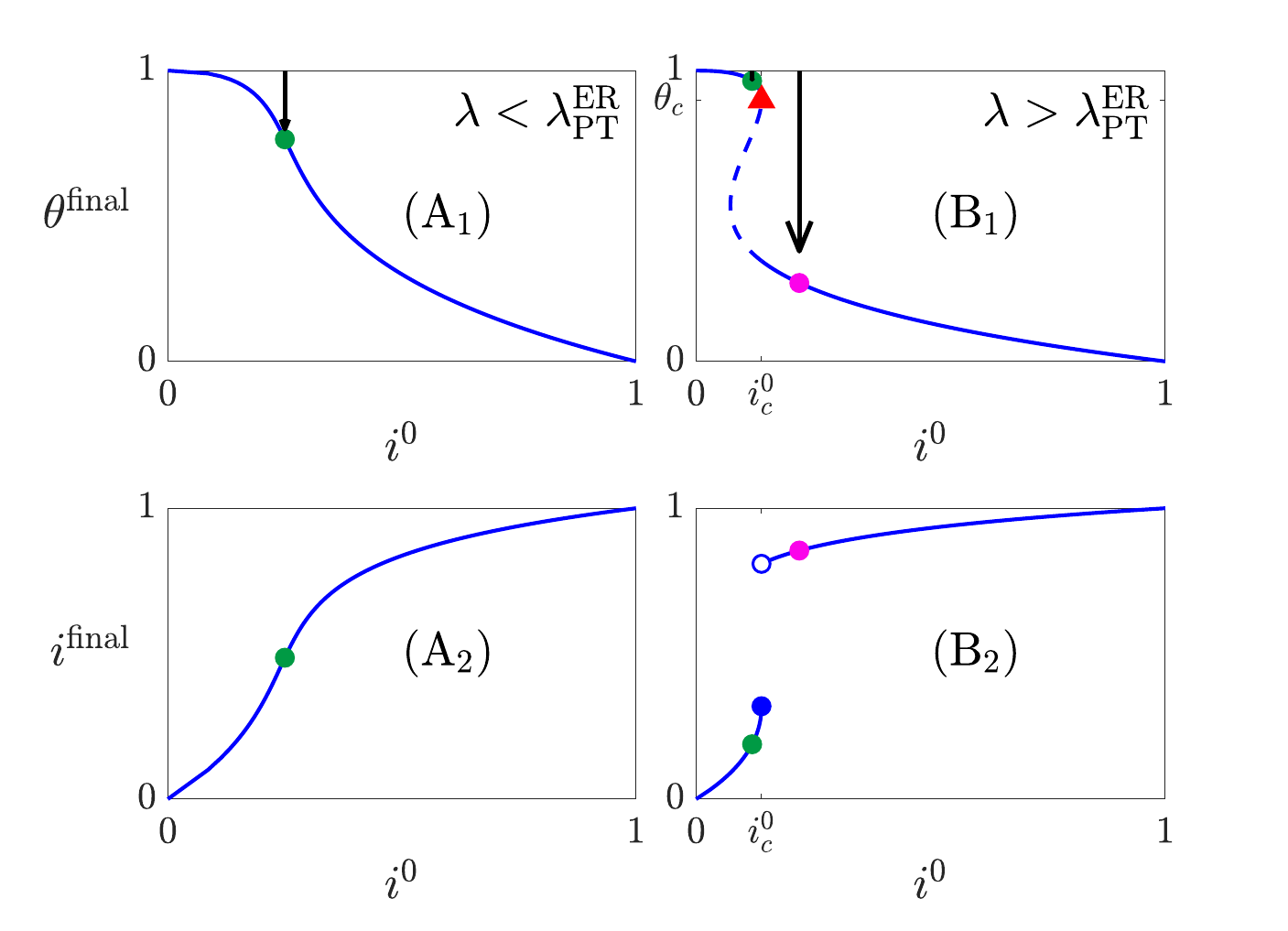}
	
\caption{ 
	($\rm A_1$) Equilibrium points
	$\FNbody(\theta;\Izero)=0$ when $\theta=\thetafinal$ (solid blue line)
	and when $\theta<\thetafinal$ (dashed blue line), see \eqref{theta_ODE}.
	Black arrows indicate that $\theta(t;\Izero)$ starts from the initial
	condition $\theta(0;\Izero)=1$ and ends at $\thetafinal$, see
	\eqref{def_theta_final}. Red triangles indicate local maxima of
	$\Izero=\UNbody(\thetafinal)$.
	($\rm A_2$) Final infection level as a function of the initial
	infection level (solid blue line), see \eqref{def_Ifinal}.
	Here, the hypernetwork is an ER $3$-body hypernetwork, see \eqref{ER}, with
	$\lambda=1.6\in
	\bigl(\lambda_{\rm GC}^{{\rm ER}},\lambdaCPT^{{\rm ER}}\bigr)$.
	While the hypernetwork contains a GC, there is no phase
	transition.
	(B) Same for
	$\lambda=2.3>\lambdaCPT^{{\rm ER}}>
	\lambda_{\rm GC}^{{\rm ER}}$.
	In both cases,
	$\lambda_{\rm GC}^{{\rm ER}}=\frac{1}{2}
	<2=\lambdaCPT^{{\rm ER}}$.
}
	\label{fig_G_N_body}
\end{figure}
By~\eqref{eq:Psi_definition}, the probability generating function of ER hypernetworks is $\Psi^{\rm ER}(\theta)=e^{-\lambda(1-\theta)}$. Substituting $\Psi^{\rm ER}$ into~\eqref{def_U} yields
\begin{equation}
	\label{eq:ER_U}
	\small
	\UNbody^{\rm ER}(\theta)
	=
	1-
	\Bigl(
	1-(1-\theta)^{\frac{1}{N-1}}
	\Bigr)
	e^{\lambda(1-\theta)}.
\end{equation}
Applying Theorem~\ref{thm:steady_state_scenarios} with $\UNbody^{\rm ER}(\theta)$ yields the following result.
\begin{theorem}
	\label{thm_ER}
			Let $N\geq3$, and consider the large-network limit of the SI model~\textup{(\ref{def:model},\ref{eqs:CM-hypernetwork})}
on  ER  hypernetworks~\eqref{ER}. Then the critical threshold for a phase transition is
\begin{equation}
	\label{lambda_c_SI_ER}
	\lambdaCPT^{{\rm ER}}(N):=\Bigl(\frac{N-1}{N-2}\Bigr)^{N-2}.
\end{equation}

\noindent $\rm (1)$	When $0<\lambda\leq\lambdaCPT^{\rm ER}$, the function $\Ifinal(\Izero;\lambda)$  is continuous on $[0,1]$.\\
$\rm (2)$ When $\lambda>\lambdaCPT^{\rm ER}$, the function $\Ifinal(\Izero;\lambda)$  undergoes a single phase transition at $\Izero_c\in(0,1)$, and is continuous on $[0,\Izero_c)$ and on $(\Izero_c,1]$. Furthermore,
			\begin{subequations}
			\begin{equation}
				\label{eq:ER_I0_c}
				\Izero_c(\lambda) :=
1-\Bigl(
1-(1-\theta_c)^{\frac{1}{N-1}}\Bigr)
e^{\lambda(1-\theta_c)},
			\end{equation}
			where $\theta_c(\lambda)$ is the largest of the two roots in $(0,1)$ of 
			\begin{equation}
								\label{eq:ER_theta_c}
(1-\theta)^{\frac{N-2}{N-1}}
-(1-\theta)=\frac{1}{(N-1)\lambda}.
			\end{equation}
						\end{subequations}
Thus, ER hypernetworks realize scenario~\textup{(A)} in Theorem~\ref{thm:steady_state_scenarios} when \(0<\lambda\leq\lambdaCPT^{\rm ER}\), and scenario~\textup{(B)} when~\(\lambda>\lambdaCPT^{\rm ER}\).
\end{theorem}
\begin{proof}
	See Appendix~\ref{appendix_thm_ER}.
\end{proof}

Fig~\ref{fig_G_N_body}$\rm A_1$ shows the equilibrium points
$\FNbody(\theta;\Izero)=0$ for~$\lambda\in\bigl(\lambdaCGC^{\rm ER},\lambdaCPT^{\rm ER}\bigr)$. The function~$\thetafinal(\Izero)$ is continuous and strictly decreasing from~$1$ to~$0$.
Thus, although
a GC  exists, $\Ifinal(\Izero)$ does not undergo a phase transition; see Fig~\ref{fig_G_N_body}$\rm A_2$.
When~${\lambda>\lambdaCPT^{\rm ER}}$, the bifurcation diagram has a saddle-node
bifurcation, see
Fig~\ref{fig_G_N_body}$\rm B_1$. Therefore,
$\Ifinal(\Izero;\lambda)$ undergoes a phase transition at
$\Izero_c(\lambda)$, see~\eqref{eq:ER_I0_c}, but is otherwise
continuous on $[0,1]$; see Fig~\ref{fig_G_N_body}$\rm B_2$.

\begin{figure}[htbp]
	\centering
		\resizebox{0.7\linewidth}{!}{%
\begin{tikzpicture}[
	x=3cm, y=6cm, scale=0.5,
	>=Stealth,
	font=\large,
	interval/.style={black, dashed, line width=1.1pt}
	]
	
	\path[fill=blue!10]
	plot[domain=2:7,samples=150,smooth,variable=\x]
	({\x},{1/(\x-1)})
	-- plot[domain=7:2.001,samples=150,smooth,variable=\x]
	({\x},{((\x-1)/(\x-2))^(\x-2)})
	-- (2,1) -- cycle;
	
	\path[fill=red!10]
	(2,1)
	-- plot[domain=2.001:7,samples=150,smooth,variable=\x]
	({\x},{((\x-1)/(\x-2))^(\x-2)})
	-- (7,3.1) -- (2,3.1) -- cycle;
	
	\draw[->,thin] (1.75,0) -- (7.35,0)
	node[right,font=\Large] {$N$};
	\draw[->,thin] (1.75,0) -- (1.75,3.25)
	node[above,font=\Large] {$\lambda$};
	
	\foreach \n in {2,...,7}{
		\draw[thin] (\n,0.035) -- (\n,-0.035)
		node[below=3pt,font=\large] {$\n$};
	}
	
	\draw[thin] (1.72,1) -- (1.78,1);
	\node[left=4pt,font=\large] at (1.75,1) {$1$};
	
	\draw[blue!65!black,solid,line width=0.9pt]
	plot[domain=2:7,samples=150,smooth,variable=\x]
	({\x},{1/(\x-1)});
	
	\draw[red!70!black,solid,line width=0.9pt]
	(2,1)
	-- plot[domain=2.001:7,samples=150,smooth,variable=\x]
	({\x},{((\x-1)/(\x-2))^(\x-2)});

	\foreach \n in {2,...,7}{
		\ifnum\n=2
		\def\ptvalue{1}
		\else
		\pgfmathsetmacro{\ptvalue}
		{((\n-1)/(\n-2))^(\n-2)}
		\fi
		
		\draw[red!70!black,fill=white,line width=0.9pt]
		(\n,\ptvalue) circle[radius=9pt];
	}
	
	\foreach \n in {2,...,7}{
		\pgfmathsetmacro{\gcvalue}{1/(\n-1)}
		
		\draw[blue!65!black,line width=0.7pt]
		plot[only marks,mark=x,mark size=9pt]
		coordinates {(\n,\gcvalue)};
	}
	
	\node[font=\Large] at (5,1.25) {GC only};
	\node[font=\Large] at (5,2.8) {GC and PT};
	
	\node[right=6pt,blue!65!black,font=\large] at (7,{1/6})
	{$\lambdaCGC^{\rm ER}$};
	
	\node[right=6pt,red!70!black,font=\large] at (7,{(6/5)^5})
	{$\lambdaCPT^{\rm ER}$};
	
\end{tikzpicture}
}
\caption{The GC threshold ($\color{blue}{\boldsymbol\times}$) and the PT threshold ($\textcolor{red}{\boldsymbol{\circ}}$) as a function of $N$ for
		ER hypernetworks, see \eqref{lambda_c_SI_ER} and \eqref{ER_lambda_GC}.
Blue region is the domain
		$\lambdaCGC^{\rm ER}<\lambda<\lambdaCPT^{\rm ER}$,
	where a GC exists but no PT  occurs. In the red region 
	$\lambda>\lambdaCPT^{\rm ER}$,
GC and  PT  co-exist.}
	\label{fig:ER_GC_not_sufficient}
\end{figure}
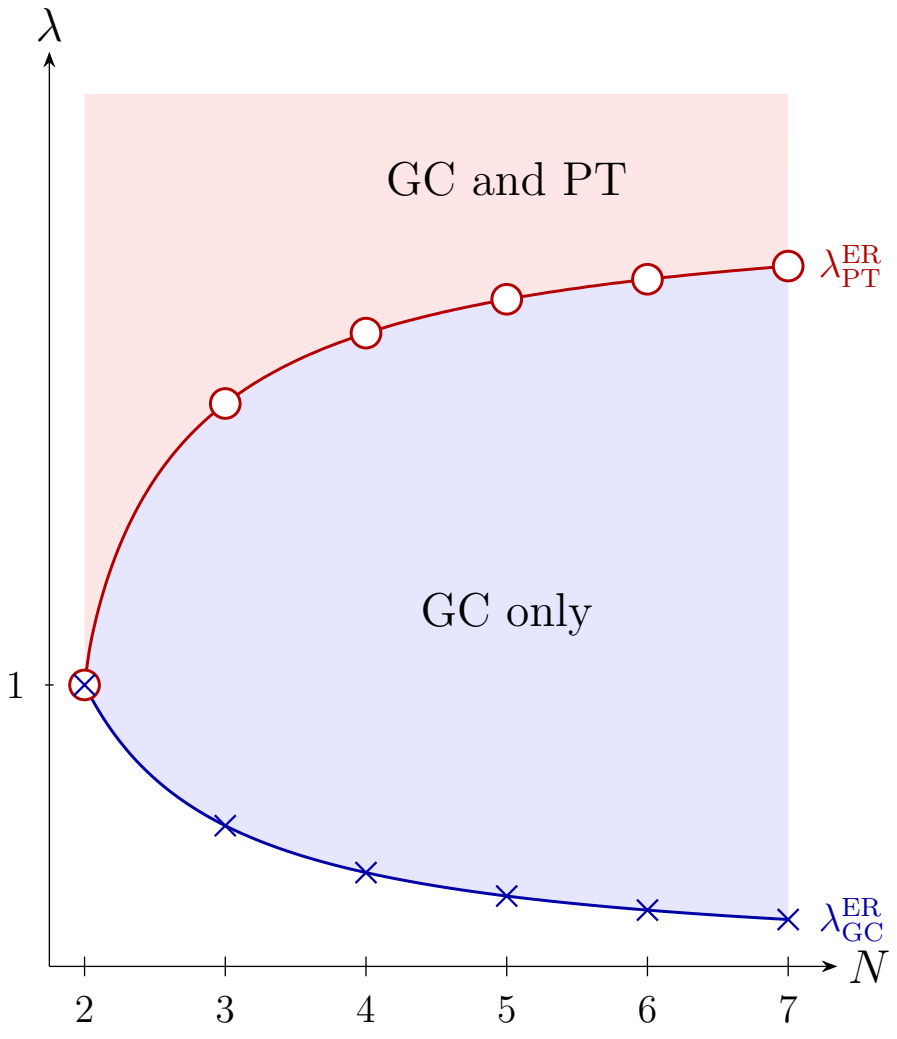

By \eqref{GC_cond}, the condition for the existence of a GC in ER hypernetworks is~$\lambda>\lambdaCGC^{{\rm ER}}$, where%
\begin{equation}
	\label{ER_lambda_GC}
	\lambdaCGC^{{\rm ER}}(N)=\frac{1}{N-1},\qquad N=3,4,\dots.
\end{equation} 
Hence, $\lambdaCGC^{{\rm ER}}(N)<1$. By \eqref{lambda_c_SI_ER}, $\lambdaCPT^{{\rm ER}}(N)>1$. Consequently, the GC threshold on ER hypernetworks is strictly smaller than the phase transition threshold:
\begin{equation}
			\label{eq:ER_GC_PT_ineq}
			\lambdaCGC^{{\rm ER}}(N)<\lambdaCPT^{{\rm ER}}(N),\qquad N=3,4,\dots.
\end{equation}
Hence, in the regime $\lambdaCGC^{{\rm ER}}<\lambda<\lambdaCPT^{{\rm ER}}$, the ER hypernetwork contains a GC, yet there is no phase transition in~$\Ifinal(\Izero)$; see Fig.~\ref{fig:ER_GC_not_sufficient}.

The difference between these thresholds is further manifested by their  dependence on~$N$. The GC threshold decreases with $N$, whereas the phase transition threshold increases with $N$, see Fig.~\ref{fig:ER_GC_not_sufficient}. Indeed, as \(N\) increases, each hyperedge connects a node to more nodes, thereby enhancing the connectivity of the hypernetwork. On the other hand,  the number of infected tail nodes required for infection to spread through a hyperedge increases, making a chain reaction less likely.

\subsection{Negative-binomial hypernetworks}
\label{sec_NB}
Consider the large-network limit of Negative-Binomial (NB) hypernetworks with mean
hyperdegree \(\lambda>0\) and a fixed dispersion parameter \(r>0\), where 
\begin{equation}
		\label{NB}
\rho_d^{\rm NB}
:=
\binom{d+r-1}{d}
\Bigl(\frac{r}{r+\lambda}\Bigr)^r
\Bigl(\frac{\lambda}{r+\lambda}\Bigr)^d,
\quad d=0,1,\cdots.
\end{equation}
By~\eqref{eq:Psi_definition}, the probability generating function of NB hypernetworks is ${\Psi^{\rm NB}(\theta)
	:=
	\bigl(1+\frac{\lambda}{r}(1-\theta)\bigr)^{-r}}$. Substituting $\Psi^{\rm NB}$ into~\eqref{def_U} yields
\begin{equation}
	\label{eq:NB_U}
	\UNbody^{\rm NB}(\theta)
	=
	1-
	\Bigl(
	1-(1-\theta)^{\frac{1}{N-1}}
	\Bigr)
	\Bigl(
	1+\frac{\lambda}{r}(1-\theta)
	\Bigr)^{r+1}.
\end{equation}
Applying Theorem~\ref{thm:steady_state_scenarios} with $\UNbody^{\rm NB}(\theta)$ yields the following result.
\begin{theorem}
	\label{thm_NB}
			Let $N\geq3$, and consider the large-network limit of the SI model~\textup{(\ref{def:model},\ref{eqs:CM-hypernetwork})}
on  NB  hypernetworks~\eqref{NB}.
Then the critical threshold for a phase transition is
\begin{equation}
	\label{lambda_c_SI_NB}
	\small
	\lambdaCPT^{{\rm NB}}
	(N,r):=\frac{r}{r+1}
	\Biggl(
	\frac{(N-1)(r+1)+1}{(N-2)(r+1)}\Biggr)^{N-2}.
\end{equation}
\noindent $\rm (1)$ When $0<\lambda\leq\lambdaCPT^{{\rm NB}}(N,r)$, the
	function $\Ifinal(\Izero;\lambda,r)$ is continuous on $[0,1]$.\\
	$\rm (2)$ When $\lambda>\lambdaCPT^{{\rm NB}}(N,r)$, the function
	$\Ifinal(\Izero;\lambda,r)$ undergoes a phase transition at
	$\Izero_c\in(0,1)$, and is continuous on $[0,\Izero_c)$ and on $(\Izero_c,1]$. Furthermore,
	\begin{subequations}
		\begin{equation}
			\label{eq:NB_I0_c}
	\Izero_c(\lambda,r)
=
1
-
\Bigl(
1-(1-\theta_c)^{\frac{1}{N-1}}
\Bigr)
\Bigl(
1+\frac{\lambda (1-\theta_c)}{r}
\Bigr)^{r+1},
		\end{equation}
		where $\theta_c$ is the largest of the two roots in $(0,1)$ of
\begin{equation}
	\label{eq:NB_theta_c}
	(r+1)(N-1)(1-\theta)^{\frac{N-2}{N-1}}
	-\bigl((r+1)(N-1)+1\bigr)(1-\theta)
	=\frac{r}{\lambda}.
\end{equation}
	\end{subequations}
Thus, NB hypernetworks realize scenario~\textup{(A)} in
Theorem~\ref{thm:steady_state_scenarios} when
$0<\lambda\leq\lambdaCPT^{{\rm NB}}$, and scenario~\textup{(B)}
when $\lambda>\lambdaCPT^{{\rm NB}}$.
\end{theorem}
\begin{proof}
	See Appendix~\ref{appendix_thm_NB}.
\end{proof}

\begin{figure}[t]
	\centering
	\includegraphics[scale=0.325]{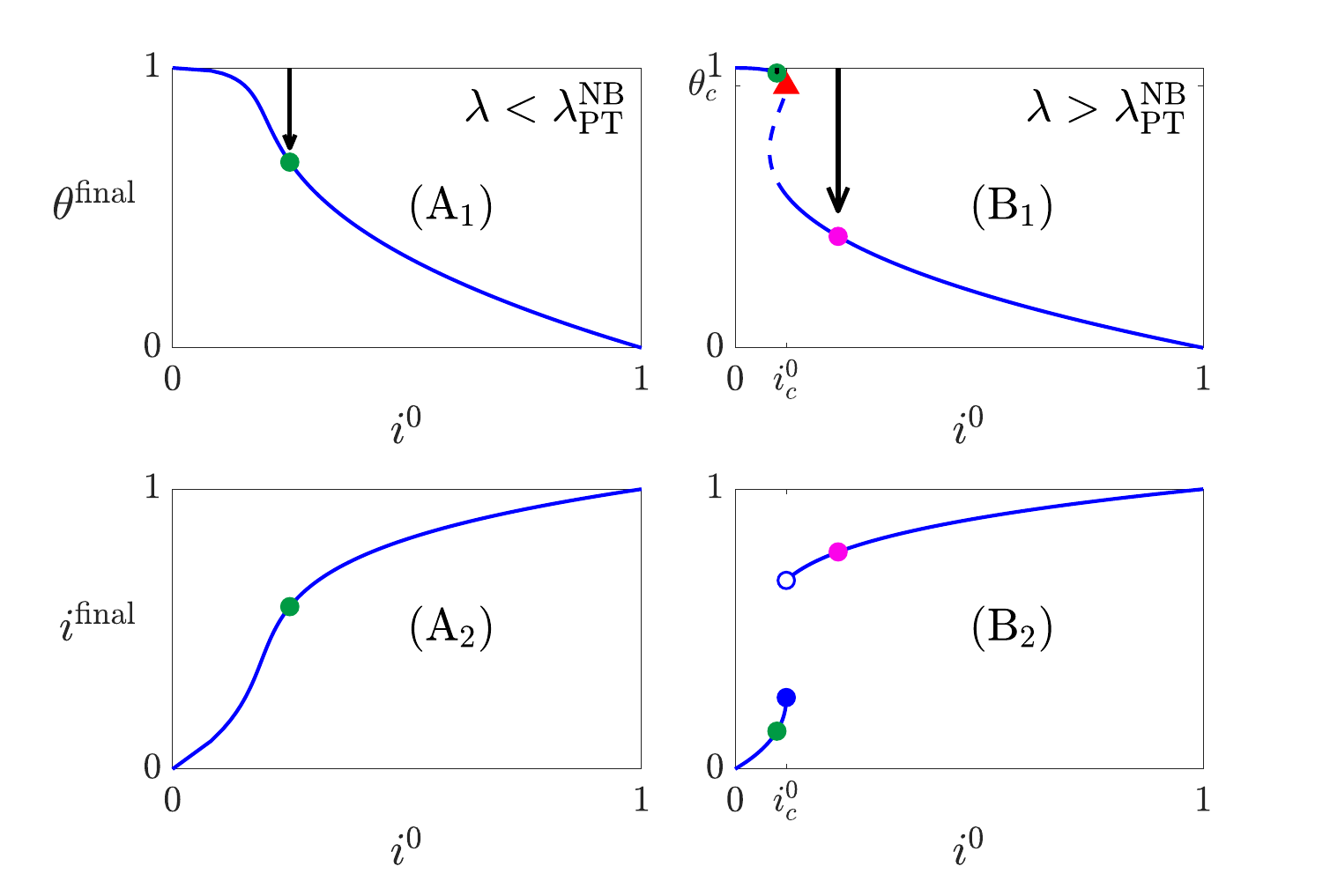}
		
\caption{
Same as
	Fig~\ref{fig_G_N_body}, but for NB networks and
	hypernetworks~\eqref{NB}.	Here, $r=2$.
	(A)~$N=2$ and
	$\lambda_{{\rm PT}}^{{\rm NB}}
	=\lambda_{{\rm GC}}^{{\rm NB}}
	=\frac{2}{3}$.
	(B)~$N=3$ and
	$\lambda_{{\rm GC}}^{{\rm NB}}
	=\frac{1}{3}
	<\frac{14}{9}
	=\lambda_{{\rm PT}}^{{\rm NB}}$.
}
	\label{fig_G_N_body_NB}
\end{figure}

As in  ER hypernetworks, the bifurcation diagram has no saddle-node
bifurcation when $0<\lambda\leq\lambdaCPT^{{\rm NB}}$, and has a saddle-node
bifurcation when $\lambda>\lambdaCPT^{{\rm NB}}$,  see Fig~\ref{fig_G_N_body_NB}.
 
By \eqref{GC_cond}, the critical threshold for the existence of a GC in NB hypernetworks is given by
\begin{equation}
	\label{NB_lambda_GC}
	\lambdaCGC^{{\rm NB}}(N)
	=
	\frac{r}{(r+1)(N-1)},
	\quad N= 3,4,\cdots.
\end{equation}
Hence, $\lambdaCGC^{\rm NB}(N)<\frac{r}{r+1}$. By~\eqref{lambda_c_SI_NB}, $\lambdaCPT^{\rm NB}(N)>\frac{r}{r+1}$. Consequently, the GC threshold on NB hypernetworks is strictly smaller than the phase transition threshold:
\begin{equation}
		\label{eq:NB_GC_PT_ineq}
			\lambdaCGC^{{\rm NB}}(N)
				<\lambdaCPT^{{\rm NB}}(N),
				\qquad N=3,4,\dots.
			\end{equation}
Hence, in the regime $\lambdaCGC^{{\rm NB}}<\lambda<\lambdaCPT^{{\rm NB}}$, the NB hypernetwork contains a GC, yet there is no phase transition in~$\Ifinal(\Izero)$. As in the ER case, for fixed~$r$, $\lambdaCGC^{\rm NB}$ decreases with $N$, whereas $\lambdaCPT^{\rm NB}$ increases with $N$.

\subsection{Regular hypernetworks}
\label{sec_reg}

Consider the large-network limit of \(\lambda\)-regular hypernetworks, in which every node belongs to exactly \(\lambda\) hyperedges, where~$\lambda=2,3,\cdots$. Thus,
\begin{equation}
	\label{reg}
	\rho_d^{\rm reg}
	:=
	\mathds{1}_{\{d=\lambda\}},
	\qquad d=0,1,\cdots.
\end{equation}
By~\eqref{eq:Psi_definition}, the probability generating function of regular hypernetworks is $\Psi^{\rm reg}(\theta):=\theta^\lambda$. Substituting $\Psi^{\rm reg}$ into~\eqref{def_U} yields
\begin{equation}
	\label{eq:reg_U}
	\small
	\UNbody^{\rm reg}(\theta)
	=  1- \frac{1-(1-\theta)^{\frac{1}{N-1}}}{\theta^{\lambda-1}}.
\end{equation}
Applying Theorem~\ref{thm:steady_state_scenarios} with $\UNbody^{\rm reg}(\theta)$ yields the following result.
\begin{theorem}[\cite{GadiGuyPaper}]
	\label{thm_reg}
	Let $N\geq3$, and consider the large-network limit of the SI model~\textup{(\ref{def:model},\ref{eqs:CM-hypernetwork})}
	on regular hypernetworks~\eqref{reg}. Then the critical threshold for a phase transition is
	\begin{equation}
		\label{lambda_c_SI_reg}
		\lambdaCPT^{{\rm reg}}(N):=2.
	\end{equation}
	\noindent $\rm (1)$ When $\lambda=\lambdaCPT^{{\rm reg}}$, the function
	$\Ifinal(\Izero;\lambda)$ is continuous on $[0,1]$.
	The hypernetwork becomes fully infected for any $\Izero\in [\Ifull,1]$, where
	\begin{equation}
		\label{eq:reg_Ifull_2}
		\Ifull=\frac{N-2}{N-1},
	\end{equation}
		\noindent $\rm (2)$ When $\lambda> \lambdaCPT^{{\rm reg}}$, the function
	$\Ifinal(\Izero;\lambda)$ undergoes a single phase transition at
	$\Izero_c=\Ifull\in(0,1)$, and is continuous on
	$[0,\Izero_c)$ and on $(\Izero_c,1]$. Furthermore,
	\begin{subequations}
		\begin{equation}
			\label{eq:reg_I0_c}
			\Izero_c(\lambda)
			=
			\Ifull(\lambda)
			=
			1-
			\frac{
				1-(1-\theta_c)^{\frac{1}{N-1}}
			}{
				\theta_c^{\lambda-1}
			},
		\end{equation}
		where $\theta_c(\lambda)$ is the unique root in $(0,1)$ of
		\begin{equation}
			\label{eq:reg_theta_c}
			\frac{
				\theta(1-\theta)^{-\frac{N-2}{N-1}}
			}{
				1-(1-\theta)^{\frac{1}{N-1}}
			}
			=
			(N-1)(\lambda-1).
		\end{equation}
	\end{subequations}
Thus, regular hypernetworks realize scenario~\textup{(C)} in Theorem~\ref{thm:steady_state_scenarios} when $\lambda=2$, and scenario~\textup{(D)} when $\lambda\geq3$.
\end{theorem}
\begin{proof}
	See Appendix~\ref{sec_i_f_Ihyper}.
\end{proof}

By \eqref{GC_cond}, the critical threshold for the existence of a GC in regular hypernetworks is given by
\begin{equation}
	\label{reg_lambda_GC}
	\lambdaCGC^{{\rm reg}}(N)
	=
	1+\frac{1}{N-1},
	\qquad N=3,4,\dots.
\end{equation}
Hence, $\lambdaCGC^{{\rm reg}}(N)<2$. Consequently, using~\eqref{lambda_c_SI_reg}, the GC threshold on regular hypernetworks is strictly smaller than the phase transition threshold:
\begin{equation}
		\label{eq:reg_GC_PT_ineq}
	\lambdaCGC^{{\rm reg}}(N) <	\lambdaCPT^{{\rm reg}},	\qquad N=3,4,\dots.
\end{equation}
Thus, $2$-regular hypernetworks contain a GC, yet~$\Ifinal(\Izero)$ does not undergo a phase transition in $[0,1]$.

There is an important qualitative difference between regular hypernetworks and the ER and NB hypernetworks considered above. For ER and NB hypernetworks, $\rho_0+\rho_1>0$, and therefore
$\Ifull=1$, see Lemma~\ref{monotonicity_theorem}. Hence, the hypernetwork becomes fully infected only at $\Izero=1$. In contrast, in regular hypernetworks, we have $\rho_0=\rho_1=0$. Therefore, $0<\Ifull<1$, see~\eqref{eq:reg_Ifull_2} and~\eqref{eq:reg_I0_c}.
When $\lambda=2$, the transition to full infection at~$\Ifull$ is continuous, whereas 
when $\lambda\geq3$, the phase transition marks the onset of full infection.

\section{Comparison between networks and hypernetworks}
\label{sec:network_vs_hypernetwork}

We now compare the spreading dynamics on hypernetworks ($N\geq3$), analyzed in the preceding sections, with those on networks ($N=2$), see~\cite{Fibich2026UnidirectionalSpreading}.

On networks, the function $\Ifinal(\Izero)$ is continuous on $(0,1]$, $\Ifinal(0)=0$, and $\lim_{\Izero\to0^+}\Ifinal(\Izero)=X$, where $X$ is the relative size of the GC. Consequently, there are three distinct steady-state scenarios:
\begin{enumerate}
	\item If $X=0$, then $\Ifinal(\Izero)$ is continuous and strictly increasing on $[0,1]$.
	\item If $0<X<1$, then $\Ifinal(\Izero)$ undergoes a phase transition at $\Izero_c=0$ and is strictly increasing on $[0,1]$.
	\item If $X=1$, then $\Ifinal(\Izero)$ undergoes a phase transition at $\Izero_c=0$ and is equal to one on $(0,1]$.
\end{enumerate}

In contrast, on hypernetworks, $\Ifinal(\Izero)$ is always continuous at $\Izero=0$, but may undergo one or more phase transitions in $(0,1)$, see Lemma~\ref{lem_sec_R_SI} and Section~\ref{sec:multiple-PT}. Moreover, even when restricted to at most one phase transition, hypernetworks exhibit five distinct steady-state scenarios, see Theorem~\ref{thm:steady_state_scenarios}.

Another qualitative difference concerns the threshold for full infection. On both networks and hypernetworks, $\Ifull=1$ if $\rho_0+\rho_1>0$. When $\rho_0=\rho_1=0$, however, $\Ifull=0$ on networks~\cite{Fibich2026UnidirectionalSpreading}, whereas $0<\Ifull<1$ on hypernetworks, see Lemma~\ref{monotonicity_theorem}. 

Furthermore, whereas the existence of a GC is a necessary and sufficient condition for a phase transition in $\Ifinal(\Izero)$ on networks, it is a necessary but not sufficient condition on hypernetworks, see Lemma~\ref{lem_sec_R_SI}.

This qualitative difference is manifested by the GC and phase transition thresholds. On networks, these thresholds coincide~\cite{Fibich2026UnidirectionalSpreading}:
\[
   \lambdaCGC(N=2)=\lambdaCPT(N=2).
\]
In contrast, on ER, NB,  and regular hypernetworks, the GC threshold is strictly smaller than the phase transition threshold, see~\eqref{eq:ER_GC_PT_ineq}, \eqref{eq:NB_GC_PT_ineq}, and~\eqref{eq:reg_GC_PT_ineq}, and also  Figs.~\ref{fig:ER_GC_not_sufficient} and~\ref{fig_G_N_body_NB}.

These qualitative differences arise because, on networks, a single infected node can infect the entire GC, whereas on hypernetworks, transmission through a hyperedge requires the presence of $N-1$ infected nodes.

\section{Random versus deterministic hypernetworks}
\label{sec:random_vs_deterministic}

It is instructive to compare random \(2\)-regular $N$-body hypernetworks, see \eqref{reg}, with  their deterministic counterpart; the $2$-regular hyperline hypernetwork, where
\begin{equation}
	\label{hyperline}
	q_{\boldsymbol{k}\to j}
	:=
	\begin{cases}
		\dfrac{q}{2},
		& \boldsymbol{k}=\{j-1,\ldots,j-(N-1)\},
		\\[2mm]
		\dfrac{q}{2},
		& \boldsymbol{k}=\{j+1,\ldots,j+(N-1)\},
		\\[2mm]
		0,
		& \text{otherwise}.
	\end{cases}
\end{equation}
Since every node in both hypernetworks has in-degree~$2$ and out-degree~$2(N-1)$, this comparison reveals the effect of having a deterministic versus a random structure.

Denote the expected infection level in the SI model \textup{(\ref{def:model},\ref{eqs:CM-hypernetwork})} on \(2\)-regular  hypernetworks
 by $\bigl[I^{2{\rm -reg}}_{N}\bigr](t;\Izero)$, and on the  hyperline \eqref{hyperline}  by $\bigl[I^{\rm 1D}_{N}\bigr](t;\Izero)$.
The following theorem shows that, while randomness has no effect on spreading on $2$-regular networks, it slows down spreading on $2$-regular hypernetworks.

\begin{theorem}
	\label{thm:comparison_2_regular_random_vs_hyperline_N_body}
	For any $0<\Izero<1$ and $t>0$,
	\begin{equation}
		\label{equation38}
		\begin{cases}
		\bigl[I^{2{\rm -reg}}_{N}\bigr](t)
		\equiv
		\bigl[I^{\rm 1D}_{N}\bigr](t),
		\qquad N=2,\\[4pt]
		\bigl[I^{2{\rm -reg}}_{N}\bigr](t)
		<
		\bigl[I^{\rm 1D}_{N}\bigr](t),
		\qquad N\geq3.
	\end{cases}
	\end{equation}
	Furthermore,
	\begin{itemize}
		\item When $N=2$, the final infection level  on both the random 2-regular networks and the 1D line satisfies
		\begin{equation}
			\label{eq701}
				\Ifinal(\Izero)
			=1, \qquad 0<\Izero\leq 1.
		\end{equation}
	\item When $N\geq3$, 
the final infection level on random $2$-regular hypernetworks satisfies
\begin{subequations}
	\label{eq40AB}
	\begin{equation}
		\begin{cases}
		\Ifinal(\Izero)	<1, & 0\leq \Izero<\Ifull,\\[2pt]
			\Ifinal(\Izero)=1, & \Ifull\leq \Izero\leq1,
		\end{cases}	
	\end{equation}
	where $\Ifull$ is given by \eqref{eq:reg_Ifull_2}. 
\end{subequations}
	In contrast, on the 1D hyperline we have
	\begin{equation}
		\label{eq41_hyperline}
		\Ifinal(\Izero)
		=1,\quad 0<\Izero\leq1.
	\end{equation}
	\end{itemize}
	
\end{theorem}
\begin{figure}
	\centering
	\includegraphics[scale=0.5]{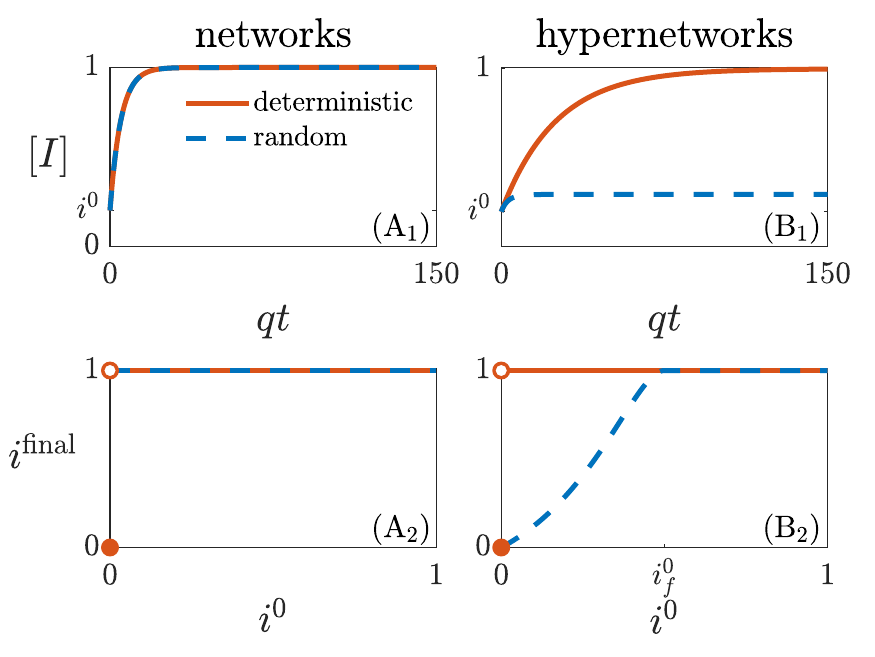}
		
\caption{($\rm A_1$) The expected infection level as a function of time on the $2$-body line (solid red line) and on random $2$-regular $2$-body  networks (dashed blue line). Here, $\Ifull=0$.
		($\rm A_2$) The expected final infection level as a function of the initial infection level on the $2$-body line (solid red line) and $2$-regular $2$-body random hypernetworks (dashed blue line) are identical.
		(B) Same as (A) but with~$N=3$. Here, $\Ifull=\frac{1}{2}$.
	}
	\label{fig_reg_vs_1D}
\end{figure}
Equation \eqref{equation38} is intuitive.
When $N=2$, random $2$-regular networks are locally equivalent to the
infinite line in the large-network limit, and so their expected infection
levels coincide; see Fig.~\ref{fig_reg_vs_1D}$\mathrm{A}$ and \cite{Fibich2026UnidirectionalSpreading}.
When $N\geq3$, a set of $N-1$ consecutive initially infected nodes on the
hyperline necessarily creates two infection  fronts that advance in both directions, see
Fig.~\ref{fig_hyperline}.
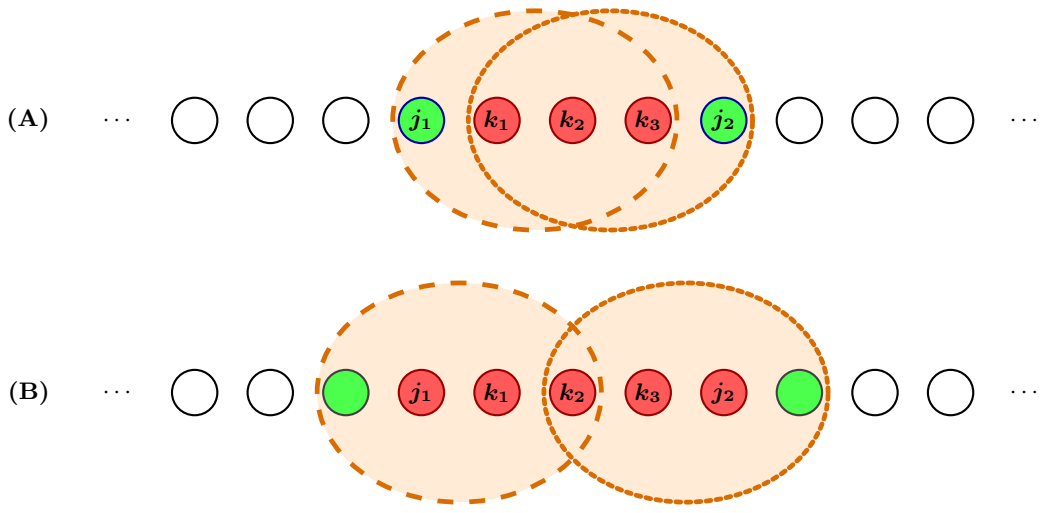
\begin{figure}
	\centering
\begin{tikzpicture}[
	scale=0.5,
	transform shape,
	vtx/.style={
		circle, draw=black!70, fill=white,
		minimum size=6mm, inner sep=0pt, font=\small
	},
	infected/.style={
		vtx, fill=red!65, draw=red!60!black
	},
	susc/.style={
		vtx, fill=green!70, draw=black!75
	},
	target/.style={
		vtx, fill=green!70, draw=blue!65!black
	},
	continuation/.style={
		vtx, fill=white, draw=black, solid
	},
	heActive/.style={
		draw=orange!85!black, line width=0.9pt
	},
	heLeft/.style={
		heActive, dashed
	},
	heRight/.style={
		heActive, densely dotted, line cap=round
	}
	]
	
	\foreach \stage/\yy/\panel/\sep in {0/0/A/0.5,1/-3.6/B/1.5}{%
		\begin{scope}[shift={(0,\yy)}]
			
			\foreach \xc in {-\sep,\sep}{%
				\path[fill=orange!16, draw=none]
				(\xc,0) ellipse [x radius=1.88, y radius=1.45];
			}
			
			\draw[heLeft]
			(-\sep,0) ellipse [x radius=1.88, y radius=1.45];
			\draw[heRight]
			(\sep,0) ellipse [x radius=1.88, y radius=1.45];
			
			\node[infected] at (-1,0) {$\boldsymbol{k_1}$};
			\node[infected] at ( 0,0) {$\boldsymbol{k_2}$};
			\node[infected] at ( 1,0) {$\boldsymbol{k_3}$};
			
			\ifnum\stage=0\relax
			\node[target] at (-2,0) {$\boldsymbol{j_1}$};
			\node[target] at ( 2,0) {$\boldsymbol{j_2}$};
			
			\foreach \x in {-5,-4,-3,3,4,5}{%
				\node[continuation] at (\x,0) {};
			}
			\node at (-6,0) {$\cdots$};
			\node at ( 6,0) {$\cdots$};
			\else
			\node[infected] at (-2,0) {$\boldsymbol{j_1}$};
			\node[infected] at ( 2,0) {$\boldsymbol{j_2}$};
			\node[susc] at (-3,0) {};
			\node[susc] at ( 3,0) {};
			
			\foreach \x in {-5,-4,4,5}{%
				\node[continuation] at (\x,0) {};
			}
			\node at (-6,0) {$\cdots$};
			\node at ( 6,0) {$\cdots$};
			\fi
			
			\node[anchor=east, font=\bfseries]
			at (-6.8,0) {(\panel)};
			
		\end{scope}%
	}
\end{tikzpicture}
	\caption{Spreading on the hyperline \eqref{hyperline}. Here, $N=4$.
		(A)~The infected nodes $\{k_1,k_2,k_3\}$ infect $j_1$ via the left orange hyperedge. Similarly, the infected nodes $\{k_1,k_2,k_3\}$ infect $j_2$ via the right orange hyperedge.
		(B)~The spreading continues on two infection fronts via the new
		orange hyperedges.}
	\label{fig_hyperline}
\end{figure}
In contrast, random $2$-regular hypernetworks are locally tree-like,
so successive hyperedges typically share only one node.
For the infection to spread via the next hyperedge, however, the shared
infected node must be accompanied by $N-2$ other infected nodes;
see Fig.~\ref{fig:hyperpath_continuations}.
Thus, a new infection does not necessarily enable the next
one, which explains the slower spreading when $N\geq3$;
see Fig~\ref{fig_reg_vs_1D}$\mathrm{B}$.

In particular, the two networks also differ as $t\to\infty$. In the random case, $\Ifull$ is strictly positive, see \eqref{eq40AB}, in accordance with Lemma~\ref{monotonicity_theorem}.
In contrast, on the hyperline, a set of $N-1$ adjacent initially infected nodes initiates ongoing spreading in both directions, eventually infecting every node; see Fig~\ref{fig_hyperline}. Such a set exists almost surely for any~$\Izero>0$, yielding \eqref{eq41_hyperline}; see also Fig~\ref{fig_reg_vs_1D}$\rm B_2$.

\section{Universality in the large-hyperdegree regime}
\label{sec:large_hyperdegree}

Consider one-parameter families of CM hypernetworks whose limiting hyperdegree distribution $\{\rho_d(\lambda)\}_{d=0}^\infty$ satisfies
\begin{equation}
	\label{eq:large_lambda_technical_condition}
	\limsup_{\lambda\to\infty}\frac{\mu_3(\lambda)}{\lambda^3}<\infty,
\end{equation}
where $\lambda$ is the mean hyperdegree and
\[
\mu_3(\lambda):=\sum_{d=3}^{\infty}d(d-1)(d-2)\rho_d(\lambda)=\Psi'''(1)
\]
is the third factorial moment of the hyperdegree distribution. Then, in the large-hyperdegree regime \(\lambda\gg1\),  a phase transition necessarily occurs, and its location is asymptotically determined solely by the ratio \(\mu_2(\lambda)/\lambda\), rather than by the full hyperdegree distribution.

\begin{figure}[t]
	\centering
	\includegraphics[scale=0.37]{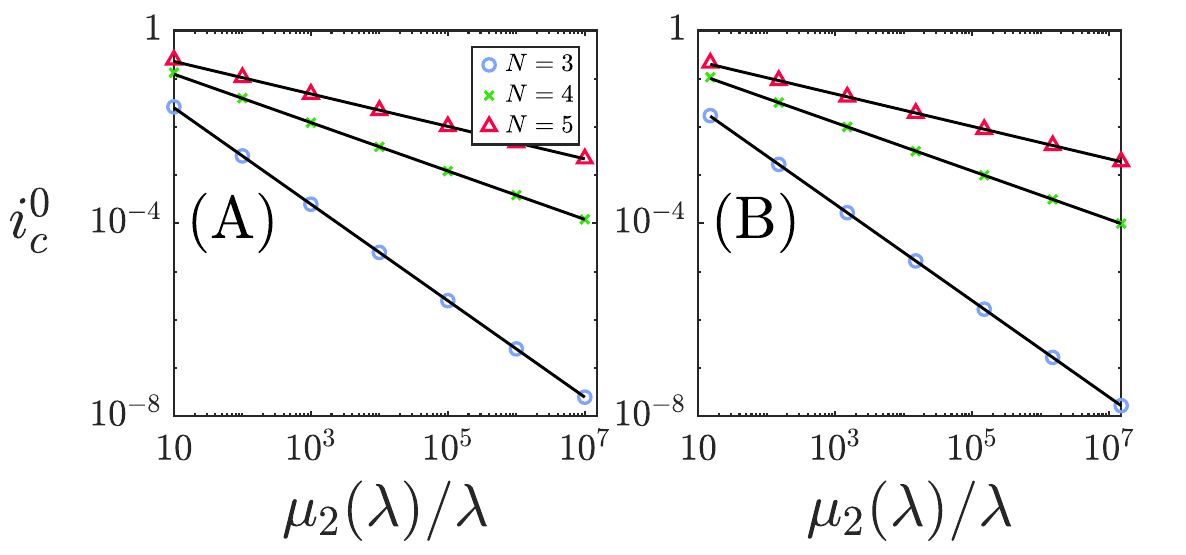}
		
	\caption{
		The large-network limit of ER hypernetworks \eqref{ER}.
		(A) Log-log plot of the critical threshold $\Izero_c(\lambda)$  as a function of ${\mu_2(\lambda)/{\lambda}=\lambda}$ for $\lambda=10,10^2,\cdots,10^7$, see~\eqref{eq:large_nu_I0_c}. The markers depict numerical simulations and the solid lines are linear fits. The slopes and prefactors obtained from the fitted lines agree with \eqref{eq:large_nu_I0_c} to two significant digits. (B)~Same as (A) but for NB hypernetworks~\eqref{NB} with $r=2$ and ${\mu_2(\lambda)/{\lambda}=\frac{3}{2}\lambda}$.
	}
	\label{fig_finite_size_rounding}
\end{figure}

\begin{theorem}
	\label{thm_large_lambda_asymptotics}
	Let $N=3,4,\dots$, and assume that~\eqref{eq:large_lambda_technical_condition} holds. Then, for all sufficiently large $\lambda$, $\Ifinal(\Izero)$ undergoes a phase transition at
	\begin{equation}
		\label{eq:large_nu_I0_c}
		\Izero_c(\lambda)
		\sim
		\frac{N-2}
		{(N-1)^{\frac{N-1}{N-2}}}
		\Biggl(\frac{\mu_2(\lambda)}{\lambda}\Biggr)^{-\frac{1}{N-2}}.
	\end{equation}
\end{theorem}
Condition~\eqref{eq:large_lambda_technical_condition} holds for regular, ER, and NB hypernetworks (see Appendix \ref{large_lambda_technical_condition_proof}). Figure~\ref{fig_finite_size_rounding} illustrates the asymptotic relation \eqref{eq:large_nu_I0_c} numerically on ER and NB hypernetworks. Note that for $\lambda$-regular hypernetworks, the asymptotic expression \eqref{eq:large_nu_I0_c} reduces to~\cite[Eq.~(12)]{GadiGuyPaper}.

\section{Conclusion}
\label{sec:conclusion}

The present work demonstrates that higher-order interactions can fundamentally change the dynamics of irreversible spreading processes. In particular, structural connectivity, as characterized by the existence of a GC, does not necessarily imply the ability of a small initial infection to spread throughout the hypernetwork. Thus, rich critical behavior can arise even in the SI model, without competing mechanisms such as infection and recovery.

From a methodological perspective, the exact reduction of the stochastic dynamics to a single autonomous ODE provides a framework for understanding how the hyperdegree distribution shapes the structure of phase transitions. While the steady-state behavior generally depends on the full hyperdegree distribution, a universal asymptotic behavior emerges in the large-hyperdegree regime, where the location of a phase transition is determined by the first two factorial moments of this distribution.

The comparison between random regular hypernetworks and the deterministic hyperline further demonstrates that identical in-degrees and out-degrees do not necessarily imply similar spreading dynamics. Hence, both the nature of the interactions and their underlying structure play a fundamental role in determining the spreading dynamics.

An interesting direction for future research is to extend the present analysis to hypernetworks with heterogeneous hyperedge sizes, particularly those in which pairwise and higher-order interactions coexist.

	\appendix

	\section{Proof of Theorem \ref{thm:f_hypernetwork}}
	\label{app:derivation_f_hypernetwork}
	\noindent
	Denote by  	\begin{equation*}
		\SRN(t):=1-\fRN(t)
	\end{equation*}
		the large-network limit of the expected susceptibility level in the SI model~\textup{(\ref{def:model},\ref{eqs:CM-hypernetwork})}, and by~$\SBd(t)$  the expected susceptibility level of hyperdegree-$d$ nodes. By the law of total expectation,
	\begin{equation}
		\SR=\sum_{d=0}^{\infty}\rho_d\,\SBd .
		\label{eq:Sbar-hyper-mix-by-hyperdegree}
	\end{equation}
A hyperdegree-$d$ node remains susceptible if and only if it is not initially infected and it avoids infection through each of its~$d$ incident hyperedges. As in the network case, in the limit $M\to\infty$, the contribution of cycles to this susceptibility probability is asymptotically negligible. Indeed, while the number of cycles of length~$L$ grows at most exponentially with~$L$, their contribution decays super-exponentially with $L$, see \cite{Fibich2026UnidirectionalSpreading}. Hence, for the computation of the expected infection level as $M\to\infty$, we may treat these~$d+1$ susceptibility events as independent, that is,
	\begin{equation}
		\SBd=(1-\Izero)\theta^d,
		\label{eq:SBd-hyper}
	\end{equation}
	where~$\theta(t;\Izero)$ is the large-network limit of the susceptibility probability of a hyperdegree-one node $j$ that can only be infected by its unique hyperedge in an otherwise  CM hypernetwork. \footnote{That is, a node with $\rm{hyperdeg}(j)=1$ and $\Izero_j=0$.} Substituting~\eqref{eq:SBd-hyper} into~\eqref{eq:Sbar-hyper-mix-by-hyperdegree} gives
	\[
	\SR=(1-\Izero)\sum_{d=0}^{\infty}\rho_d\theta^d
	=(1-\Izero)\Psi(\theta),
	\]
	which proves~\eqref{eq:f_hypernetwork}.
	
	To obtain the ODE~\eqref{theta_ODE} for~$\theta(t;\Izero)$, let~$\theta_{\boldsymbol{d}}$ denote the susceptibility probability of a hyperdegree-one node~$j$ that can only be infected by peer effects, conditional on the~$N-1$ tail nodes $\boldsymbol{k}:=\{k_1,\cdots,k_{N-1}\}$ in its unique incoming hyperedge $\boldsymbol{k}\to j$ having hyperdegrees~$\boldsymbol{d}:=(d_{k_1},\ldots,d_{k_{N-1}})$.
	Each tail node $k\in\boldsymbol{k}$ has hyperdegree~$d_k$ with probability  $\frac{d_k\rho_{d_k}}{\lambda}$ \cite{Chodrow2020}. By the law of total expectation,
	\begin{equation}
		\theta
		=
		\sum_{\boldsymbol{d}\in\mathbb{N}^{N-1}}\theta_{\boldsymbol{d}}
		\prod_{d\in\boldsymbol{d}}\frac{d\rho_{d}}{\lambda}.
		\label{eq:theta-hyper-mix-by-neighbordeg}
	\end{equation}

The stochastic dynamics of~\eqref{def:model} can be modeled \emph{exactly} by the master equations~\cite[Eq.~(3)]{GadiGuyPaper}. Let $\Omega$ be a non-empty finite subset of nodes and let $S_\Omega$ denote the event that all nodes in $\Omega$ are susceptible at time $t$. Then
\begin{subequations}
	\label{Master_equations}
	\begin{equation}
		\label{ME_final}
		\frac{d[S_{\Omega}]}{dt}=-\hspace{-0.3cm}
		\sum_{\boldsymbol{k}\in\binom{\Omega^c}{N-1}}
		\hspace{-0.3cm}q_{\boldsymbol{k}\rightarrow\Omega}\sum_{i=0}^{N-1}(-1)^{i}
		\sum_{\boldsymbol{n}\in\binom{\boldsymbol{k}}{i}}\Big[S_{\Omega\cup\boldsymbol{n}}\Big],
	\end{equation}
	where $\Omega^c:=\mathcal{M}\setminus\Omega$, and $q_{\boldsymbol{k}\to\Omega}:=\sum_{m\in\Omega}q_{\boldsymbol{k}\to m}$ is the infection rate of the nodes in $\Omega$ due to the $N-1$ tail nodes in $\boldsymbol{k}$.
	The initial conditions are
	\begin{equation}
		\label{ME_final_IC}
		[S_{\Omega}](0)=\prod_{m\in\Omega}(1-i_m^0),
		\qquad \Omega\subseteq\mathcal{M}. 
	\end{equation}
\end{subequations}
Substituting $\Omega=\{j\}$ and $i^0_j=0$  in~\eqref{Master_equations} and using \eqref{eq:CM-hypernetwork} gives
	\begin{equation}
		\label{eq_S_j}
		\frac{d\theta_{\boldsymbol{d}}}{d\tau}
		+
		\theta_{\boldsymbol{d}}
		=
		-
		\sum_{i=1}^{N-1}(-1)^i
\sum_{\boldsymbol{n}\in\binom{\boldsymbol{k}}{i}}
		[S_{\{j\}\cup\boldsymbol{n}}],\qquad \theta_{\boldsymbol{d}}(0)=1,
	\end{equation}
	where $\tau:=\frac{qt}{\lambda}$.
	Let~\([\widetilde{\cdot}]\) denote probabilities in the modified hypernetwork~\(\widetilde{\mathcal{N}}\), obtained by deleting the directed hyperedge~${\boldsymbol{k}\to j}$. Then \(j\) is an isolated node in~\(\widetilde{\mathcal{N}}\).
	Since $j$ can only become infected by the node set $\boldsymbol{k}$, this deletion does not affect the susceptibility probabilities of the nodes in~\(\boldsymbol{k}\). Therefore,
	\begin{subequations}
\label{S_j_n}
	\begin{equation}
	[S_{\boldsymbol{n}}]=	[\widetilde{S_{\boldsymbol{n}}}],
	\qquad \boldsymbol{n}\subseteq\boldsymbol{k},
\end{equation}
and for any $1\leq i \leq N-1$,
	\begin{equation}
	[S_{\{j\}\cup\boldsymbol{n}}]=	[\widetilde{S_{\{j\}\cup\boldsymbol{n}}}]
		=
		[\widetilde{S_{\{j\}}}]
		[\widetilde{S_{\boldsymbol{n}}}],
		\qquad \boldsymbol{n}\in\binom{\boldsymbol{k}}{{i}}.
	\end{equation}
		Moreover, since $j$ is initially susceptible and isolated in~$\widetilde{\mathcal{N}}$, we have
		\begin{equation}
[\widetilde{S_{\{j\}}}]=1.
		\end{equation}
		 By the locally tree-like structure in the large-network limit, the susceptibility events of the nodes in \(\boldsymbol n\) are mutually independent in~$\widetilde{\mathcal{N}}$. Therefore,
	\begin{equation}
[\widetilde{S_{\boldsymbol n}}]
=
\prod_{n\in\boldsymbol n}[\widetilde{S_{\{n\}}}]
	\end{equation}
			\end{subequations}
	Substituting~\eqref{S_j_n} into~\eqref{eq_S_j} gives
	\begin{equation}
		\label{eq_S_j2}
		\frac{d\theta_{\boldsymbol{d}}}{d\tau}
		+
		\theta_{\boldsymbol{d}}
		=
		-
		\sum_{i=1}^{N-1}(-1)^i
\sum_{\boldsymbol{n}\in\binom{\boldsymbol{k}}{i}}
	\prod_{n\in\boldsymbol{n}}[S_{\{n\}}].
	\end{equation}
	For each \(n\in\boldsymbol{n}\subseteq\boldsymbol{k}\), the node~\(n\) has hyperdegree~\(d_n\). However, since the hyperdegree-one node~\(j\) cannot infect $n$, the node~\(n\) effectively behaves as a node of hyperdegree~\(d_n-1\) in a CM hypernetwork. Therefore, by~\eqref{eq:SBd-hyper},
	\begin{equation}
		[S_{\{n\}}]
		=
		(1-\Izero)\theta^{\, d_n-1},\qquad n\in\boldsymbol{n}.
		\label{eq:S_km}
	\end{equation}
Substituting \eqref{eq:S_km} into \eqref{eq_S_j2} gives
\begin{equation}
	\label{eq3}
\begin{aligned}
		\frac{d\theta_{\boldsymbol{d}}}{d\tau}
	+
	\theta_{\boldsymbol{d}}
	&=
	-
	\sum_{i=1}^{N-1}(-1)^i
	\sum_{\boldsymbol{n}\in\binom{\boldsymbol{k}}{i}}
	\prod_{n\in\boldsymbol{n}}(1-\Izero)\theta^{\, d_n-1}\\
	&=	
	-
	\sum_{i=1}^{N-1}(-1)^i
	\sum_{\boldsymbol{n}\in\binom{\boldsymbol{k}}{i}}
	\prod_{n\in\boldsymbol{n}}a_{d_n},\qquad 	\theta_{\boldsymbol{d}}(0)	
	=1,
\end{aligned}
\end{equation}
where
	\begin{equation}
		\label{def_a_n}
		a_{d_n}:=(1-\Izero)\theta^{{d_n}-1},\qquad {d_n}\in\boldsymbol{d}.
	\end{equation}
	
	We claim that
	\begin{equation}
		\label{eq:finite_product_expansion}
		\prod_{n\in\boldsymbol{k}}(1-a_{d_n})
		=
		1+
		\sum_{i=1}^{N-1}(-1)^i
		\sum_{\boldsymbol{n}\in\binom{\boldsymbol{k}}{i}}
		\prod_{n\in\boldsymbol{n}}a_{d_n}.
	\end{equation}
Indeed, each term in the expansion of the product on the left-hand side
is obtained by choosing, for every entry $d$ of $\boldsymbol{d}$,
either the factor $1$ or the factor $-a_d$.
Since each entry corresponds to a node in $\boldsymbol{k}$,
the terms in which $-a_d$ is chosen for exactly
$i\in\{0,\cdots,N-1\}$ entries are indexed by
the subsets $\boldsymbol{n}\in\binom{\boldsymbol{k}}{i}$,
and their total contribution is $
(-1)^i
\sum_{\boldsymbol{n}\in\binom{\boldsymbol{k}}{i}}
\prod_{n\in\boldsymbol{n}}a_{d_n}$.

Substituting \eqref{def_a_n} and \eqref{eq:finite_product_expansion}
in \eqref{eq3} gives
\[
\frac{d\theta_{\boldsymbol{d}}}{d\tau}
=
1-\theta_{\boldsymbol{d}}
-\prod_{d\in\boldsymbol{d}}
\bigl(1-(1-\Izero)\theta^{\,d-1}\bigr),
\qquad
\theta_{\boldsymbol{d}}(0)=1.
\]
	Multiplying both sides by $
	\prod_{d_k\in\boldsymbol{d}}\frac{d_k\rho_{d_k}}{\lambda}$, summing over all~\(\boldsymbol{d}:=(d_1,\cdots,d_{N-1})\in\mathbb{N}^{N-1}\), and using the identity
	\[ 1=\left(
	\frac{1}{\lambda}\sum_{d=1}^{\infty}d\rho_{d}
	\right)^{N-1}=
\sum_{\boldsymbol{d}\in\mathbb{N}^{N-1}}
\prod_{d_k\in\boldsymbol{d}}\frac{d_k \rho_{d_k}}{\lambda}
,
\]
see \eqref{def:lambda},
we obtain
	\[
\begin{aligned}
		\frac{d}{d\tau}
	\sum_{\boldsymbol{d}\in\mathbb{N}^{N-1}}\theta_{\boldsymbol{d}}
	&\prod_{d_k\in\boldsymbol{d}}\frac{d_k \rho_{d_k}}{\lambda}
	=1
	-
	\sum_{\boldsymbol{d}\in\mathbb{N}^{N-1}}\theta_{\boldsymbol{d}}
	\prod_{d_k\in\boldsymbol{d}}\frac{d_k\rho_{d_k}}{\lambda}\\
	&-
	\sum_{\boldsymbol{d}\in\mathbb{N}^{N-1}}
	\prod_{d_k\in\boldsymbol{d}}\Biggl(\frac{d_k\rho_{d_k}}{\lambda}
	\bigl(1-(1-\Izero)\theta^{d_k-1}\bigr)\Biggr).
\end{aligned}
	\]
	Substituting~\eqref{eq:theta-hyper-mix-by-neighbordeg} and noting that
\[			\sum_{\boldsymbol{d}\in\mathbb{N}^{N-1}}
\prod_{d_n\in\boldsymbol{d}} a_{d_n}
=\Bigl(\sum_{d=1}^{\infty}a_{d}\Bigr)^{N-1},\qquad \boldsymbol{d}=(d_1,\cdots,d_{N-1}),\]
	gives
\[		\frac{d\theta}{d\tau}
=1
-\theta
-
\Bigl(		\sum_{d=1}^{\infty}
\frac{d\rho_d}{\lambda}
\left(1-(1-\Izero)\theta^{d-1}\right)\Bigr)^{N-1}.
\]
The initial condition is $\theta(0;\Izero)=1$, see~\eqref{eq_S_j}.
	Recalling that $
	\sum_{d=1}^{\infty}\frac{d\rho_d}{\lambda}=1$ and $
	\Psi'(\theta)=\sum_{d=1}^{\infty}d\rho_d\theta^{d-1}$, see \eqref{eq:Psi_definition}, completes the proof.

\section{Proof of Lemma~\ref{lem_sec_R_SI}}
\label{sec_R_SI}
Cases 1 and 2 follow from the preceding arguments. To prove Part~3, suppose that $\Ifinal(\Izero)$ has a jump discontinuity at $\Izero_c\in(0,1)$.
	By Conditions~\ref{C1}-\ref{C3}, there exists
	$\theta_c\in(0,1)$ such that $
	\UNbody(\theta_c)=\Izero_c$ and $	\frac{d\UNbody}{d\theta}(\theta_c)=0$.
	Differentiating \eqref{def_U} and using these identities yields
	\[
	1=
	(N-1)(1-\Izero_c)
	\frac{\Psi''(\theta_c)}{\lambda}
	(1-\theta_c)^{\frac{N-2}{N-1}}.
	\]
	Since
	\begin{equation*}
		\label{inequalities_PT}
		\small
		0<1-\Izero_c<1,\,\, 0<\Psi''(\theta_c)\leq\mu_2,\,\,  0<(1-\theta_c)^{\frac{N-2}{N-1}}<1,
	\end{equation*}
 we obtain
\[
(N-1)\frac{\mu_2}{\lambda}
=
\frac{1}{1-\Izero_c}
\frac{\mu_2}{\Psi''(\theta_c)}
\frac{1}{(1-\theta_c)^{\frac{N-2}{N-1}}}
>1
\]
which is condition \eqref{GC_cond} for the existence of a GC. However, the existence of a GC is not a sufficient condition for a PT, as illustrated by the strict inequalities~\eqref{eq:ER_GC_PT_ineq}, \eqref{eq:NB_GC_PT_ineq}, and~\eqref{eq:reg_GC_PT_ineq}.

\section{Proof of Lemma~\ref{monotonicity_theorem}}
\label{appendix_monotonicity_theorem}

By~\eqref{eq:final_infection_level}, for any $0\leq\Izero<1$,
\begin{equation}
	\label{eq:iff}
	\Ifinal(\Izero)=1\quad\iff\quad\Psi(\thetafinal(\Izero))=0.
\end{equation}

\begin{itemize}
	\item If $\rho_0>0$, then $\Psi(\theta)\geq\rho_0>0$, and hence $\Ifull=1$. 

    \item If $\rho_0=0$, then $\Psi(\theta)=0$ if and only if $\theta=0$. Therefore,
\[
\Ifull=\inf\{0<\Izero\leq1\,\big\vert\,\thetafinal(\Izero)=0\}.
\]
If $\rho_1>0$, then by~\eqref{eq:thetafinal(i^0)A2}, 
$$
   \inf\{0<\Izero\leq1\,\big\vert\,\thetafinal(\Izero)=0\}=1,
$$
and so $\Ifull=1$. If $\rho_1=0$, then by~\eqref{eq:thetafinal(i^0)B2}, 
$$
   \inf\{0<\Izero\leq1\,\big\vert\,\thetafinal(\Izero)=0\}=i^0_*\in(0,1),
$$
and so 
\begin{equation}
	\label{eq:i^0_f=i^0_*}
	\Ifull=i^0_*\in(0,1).
\end{equation}
\end{itemize}
This establishes~\eqref{eq_I_full}.

By~\eqref{eqs:thetafinal(i^0)}, $\thetafinal(\Izero)$ is non-increasing in $\Izero$. Hence, both factors in $(1-\Izero)\Psi(\thetafinal(\Izero))$ are non-negative and non-increasing in $\Izero$. Therefore, by~\eqref{eq:final_infection_level}, $\Ifinal(\Izero)$ is non-decreasing on $[0,1]$. Moreover, since $1-\Izero$ is strictly decreasing and $\Psi(\thetafinal(\Izero))>0$ for $\Izero<\Ifull$, $\Ifinal(\Izero)$ is strictly increasing on $[0,\Ifull]$. Consequently, by the definition of $\Ifull$, $\Ifinal(\Izero)$ is identically one on $(\Ifull,1]$.

\section{Proof of Theorem~\ref{thm:steady_state_scenarios}}
\label{appendix_proof_thm_steady_state_scenarios}

\begin{enumerate}
	\renewcommand{\labelenumi}{\textup{(\Alph{enumi})}}
	
	\item
	Since $\rho_0+\rho_1>0$, $\Ifinal(\Izero)$ is strictly increasing on $[0,1]$ by Lemma~\ref{monotonicity_theorem}.
	Since \ref{C1}--\ref{C3} do not hold for any
	$\Izero\in(0,1)$, $\Ifinal(\Izero)$ is continuous on $[0,1]$ by Lemma~\ref{lem_sec_R_SI}.
	
	\item
	Since $\rho_0+\rho_1>0$, $\Ifinal(\Izero)$ is strictly increasing on $[0,1]$ by Lemma~\ref{monotonicity_theorem}. Since \ref{C1}--\ref{C3} hold at a unique $\Izero_c\in(0,1)$, $\Ifinal(\Izero)$ undergoes a single phase transition at $\Izero_c$ and is thus continuous elsewhere  by Lemma~\ref{lem_sec_R_SI}.
	
	\item
	Since $\rho_0=\rho_1=0$, $\Ifinal(\Izero)$ is strictly increasing on $[0,\Ifull]$
	and is identically one on $(\Ifull,1]$ for some $0<\Ifull<1$ by  Lemma~\ref{monotonicity_theorem}.
	Since \ref{C1}--\ref{C3} do not hold for any
	$\Izero\in(0,1)$, $\Ifinal(\Izero)$ is continuous on $[0,1]$ by Lemma~\ref{lem_sec_R_SI}.
	
	\item Since $\rho_0=\rho_1=0$, $\Ifinal(\Izero)$ is strictly increasing on $[0,\Ifull]$ and is identically one on $(\Ifull,1]$ for some $0<\Ifull<1$ by Lemma~\ref{monotonicity_theorem}. Moreover, \eqref{eq:i^0_*} and~\eqref{eq:i^0_f=i^0_*} give
	\begin{equation}
		\label{eq:Ifull_max_U}
		\Ifull=i^0_*=\max_{\theta\in[0,1]}\UNbody(\theta),\quad \text{if } \rho_0=\rho_1=0.
	\end{equation}
	Let $\theta_*$ be the rightmost global maximum point of $\UNbody(\theta)$ on $[0,1]$. By assumption, $\theta_*\in(0,1)$, regardless of whether the global maximum is also attained at $\theta=0$. Since $\Ifull=\UNbody(\theta_*)$, Conditions~\ref{C1}--\ref{C3} hold at $\Izero=\Ifull$. Consequently, by Lemma~\ref{lem_sec_R_SI} and the uniqueness assumption, $\Ifinal(\Izero)$ undergoes a single phase transition at $\Ifull$ and is continuous elsewhere.
	
	By~\eqref{eq:thetafinal(i^0)B}, $\thetafinal(\Ifull)=\theta_*$. Since $\UNbody(\theta)$ is analytic on $(0,1)$, it is strictly decreasing immediately to the right of its rightmost global maximum point $\theta_*$. Hence, for $\Izero$ sufficiently close to $\Ifull$ from below, $\thetafinal(\Izero)$ lies on this branch. By continuity of the inverse of this branch, $\thetafinal(\Izero)$, and hence $\Ifinal(\Izero)$, is left-continuous at $\Ifull$.

	\item Since $\rho_0=\rho_1=0$, $\Ifinal(\Izero)$ is strictly increasing on $[0,\Ifull]$ and is identically one on $(\Ifull,1]$ for some $0<\Ifull<1$ by Lemma~\ref{monotonicity_theorem}. By assumption, Conditions~\ref{C1}--\ref{C3} hold at a unique $\Izero_c\in(0,1)$. Let $\theta_c\in(0,1)$ be a corresponding point. Since the global maximum of $\UNbody(\theta)$ is attained only at $\theta=0$, it follows from~\eqref{eq:Ifull_max_U} that
	\[
	\Izero_c=\UNbody(\theta_c)<\UNbody(0)=\Ifull.
	\]
	Hence, by Lemma~\ref{lem_sec_R_SI}, $\Ifinal(\Izero)$ undergoes a single phase transition at $\Izero_c\in(0,\Ifull)$ and is continuous elsewhere.

\end{enumerate}

\section{Proof of Theorem \ref{thm_ER}}
\label{appendix_thm_ER}

Since $\rho_0+\rho_1>0$, it suffices to determine the values of $\Izero_c\in(0,1)$ for which Conditions~\ref{C1}--\ref{C3} hold. Differentiating \eqref{eq:ER_U}, we obtain
\begin{subequations}
	\label{eq:ER_U_derivative}
	\begin{equation}
		\frac{d\UNbody^{\rm ER}}{d\theta}
		=
		\frac{
			e^{\lambda(1-\theta)}	\Bigl(
			\lambda h(\theta)-1
			\Bigr)
		}{
			(N-1)(1-\theta)^{\frac{N-2}{N-1}}
		},
	\end{equation}
	where
	\begin{equation}
		h(\theta)
		:=
		(N-1)
		\Bigl(
		(1-\theta)^{\frac{N-2}{N-1}}
		-(1-\theta)
		\Bigr).
	\end{equation}
\end{subequations}
The critical points of \(\UNbody^{\rm ER}(\theta)\) in \((0,1)\) satisfy
\begin{equation}
	\label{eq:ER_theta_critical_equation_U}
	h(\theta)=\frac{1}{\lambda}. %
\end{equation}

Differentiating \(h(\theta)\), we obtain
\[
h'(\theta)
=
(N-1)
-
(N-2)(1-\theta)^{-\frac{1}{N-1}}.
\]
Therefore,
\begin{equation}
	\label{eq:ER_h_derivative}
	\begin{cases}
		h'(\theta)>0,&\quad 0<\theta<\theta_{0},\\
		h'(\theta)<0,&\quad \theta_{0}<\theta<1,
	\end{cases}
\end{equation}
where $\theta_0
:=
1-\left(\frac{N-2}{N-1}\right)^{N-1}$. 
Since \(h(0)=h(1)=0\), \(\theta_0\)~is the unique maximum point of \(h\) in \((0,1)\). By~\eqref{lambda_c_SI_ER},
\begin{equation}
	\label{eq:ER_max_h}\small
	\max_{0<\theta<1}h(\theta)
	=
	h(\theta_0)
	=
	\frac{1}{\lambdaCPT^{\rm ER}(N)}.
\end{equation}
We distinguish between the following cases:\\
$\bullet$ When \(0<\lambda<\lambdaCPT^{\rm ER}(N)\), then by
\eqref{eq:ER_max_h},
\[
\lambda h(\theta) \le  \lambda h(\theta_0) =\frac{\lambda}{\lambdaCPT^{\rm ER}(N)}<1,
\quad 0<\theta<1.
\]
Therefore, by \eqref{eq:ER_U_derivative},
\[
\frac{d\UNbody^{\rm ER}}{d\theta}(\theta)<0,
\qquad 0<\theta<1.
\]
Hence, there is no $\theta_c \in (0,1)$ for which \ref{C1}--\ref{C3} hold, and so we are in scenario~A.\\
$\bullet$ When \(\lambda=\lambdaCPT^{\rm ER}(N)\), then
\[
\frac{d\UNbody^{\rm ER}}{d\theta}(\theta)\leq0,
\qquad 0<\theta<1,
\]
with equality only at \(\theta=\theta_0\). Hence, there is no $\theta_c \in (0,1)$ for which \ref{C1}--\ref{C3} hold, and so we are also in scenario~A.\\
$\bullet$ When \(\lambda>\lambdaCPT^{\rm ER}(N)\), then 
\[
 \lambda h(\theta_0)>1.
\]
Since \(h(\theta)\) increases from \(h(0)=0\) to \(h(\theta_0)\), and
then decreases from \(h(\theta_0)\) to \(h(1)=0\), equation
\eqref{eq:ER_theta_critical_equation_U} has exactly two solutions in
\((0,1)\). Denote them by \(\theta_-\) and \(\theta_+\), where
\[
0<\theta_-<\theta_0<\theta_+<1.
\]
The point~$\theta_-$ is a local minimum of $\UNbody^{\rm ER}(\theta)$, whereas $\theta_+$ is a local maximum and a global maximum on $[\theta_+,1]$. Moreover, since $\UNbody^{\rm ER}(\theta)$ is strictly decreasing on $(\theta_+,1)$ and $\UNbody^{\rm ER}(1)=0$, we have $0<\UNbody^{\rm ER}(\theta_+)<1$. Hence, Conditions~\ref{C1}--\ref{C3} are satisfied at the unique point $\theta_c:=\theta_+$. Therefore, we are in scenario~\textup{(B)}. Since $\theta_c$ is the larger of the two roots of~\eqref{eq:ER_theta_critical_equation_U}, we obtain~\eqref{eq:ER_theta_c}. Substituting $\theta_c$ in~\eqref{eq:ER_U} yields~\eqref{eq:ER_I0_c}.

\section{Proof of Theorem \ref{thm_NB}}
\label{appendix_thm_NB}

Since $\rho_0+\rho_1>0$, it suffices to determine the values of $\Izero_c\in(0,1)$ for which Conditions~\ref{C1}--\ref{C3} hold. Differentiating \(\UNbody^{\rm NB}(\theta)\), we obtain
\begin{equation}
	\label{eq:NB_U_derivative}
	\begin{aligned}
		\frac{d\UNbody^{\rm NB}}{d\theta}
		=
		\frac{ \bigl(
			1+\frac{\lambda}{r}(1-\theta)
			\bigr)^r \bigl(\lambda
			h(\theta)-r
			\bigr)}
		{r(N-1)(1-\theta)^{\frac{N-2}{N-1}}}
	,
	\end{aligned}
\end{equation}
where
\[
\small
		h
:=
(1-\theta)^{\frac{N-2}{N-1}}
\Bigl(
(r+1)(N-1)
\bigl(
1-(1-\theta)^{\frac{1}{N-1}}
\bigr) -
(1-\theta)^{\frac{1}{N-1}}
\Bigr).
\]
The critical points of \(\UNbody^{\rm NB}\) in \((0,1)\) satisfy
\begin{equation}
	\label{eq:NB_theta_critical_equation_U}
	h(\theta) =	\frac{r}{\lambda}.
\end{equation}
Differentiating \(h(\theta)\), we obtain
\[
   h'(\theta) = \bigl((r+1)(N-1)+1\bigr)-(r+1)(N-2)(1-\theta)^{-\frac{1}{N-1}} .
\]
Therefore, \eqref{eq:ER_h_derivative} holds with 
\[
\theta_0
:=
1-
\biggl(
\frac{(r+1)(N-2)}
{(r+1)(N-1)+1}
\biggr)^{N-1},
\]
Thus \(h(\theta)\) attains its unique maximum at \(\theta=\theta_0\).
Moreover,
\[
	\max_{0<\theta<1}h(\theta)
= h(\theta_0)
=
(r+1)
\Biggl(
\frac{(r+1)(N-2)}
{(r+1)(N-1)+1}
\Biggr)^{N-2},
\]
Equivalently, by \eqref{lambda_c_SI_NB},
\begin{equation}
	\label{eq:NB_max}
	h(\theta)
	\leq
	h(\theta_0)
	=
	\frac{r}{\lambdaCPT^{\rm NB}(N,r)},
	\qquad 0<\theta<1.
\end{equation}

We distinguish between the following cases.

\(\bullet\) When \(0<\lambda<\lambdaCPT^{\rm NB}(N,r)\), then by
\eqref{eq:NB_max},
\[
\lambda h(\theta) \le  \frac{\lambda r}{\lambdaCPT^{\rm NB}(N,r)} <r,
\qquad 0<\theta<1.
\]
Therefore, by \eqref{eq:NB_U_derivative},
\[
\frac{d\UNbody^{\rm NB}}{d\theta}<0,
\qquad 0<\theta<1.
\]
Hence, there is no $\theta_c \in (0,1)$ for which \ref{C1}--\ref{C3} hold, and so we are in scenario~A.

\(\bullet\) When \(\lambda=\lambdaCPT^{\rm NB}(N,r)\), then 
\[
\frac{d\UNbody^{\rm NB}}{d\theta}\leq0,
\qquad 0<\theta<1,
\]
with equality only at \(\theta=\theta_0\).  Hence, there is no $\theta_c \in (0,1)$ for which \ref{C1}--\ref{C3} hold, and so we are also in scenario~A.

\(\bullet\) When \(\lambda>\lambdaCPT^{\rm NB}(N,r)\), then by
\eqref{eq:NB_max},
\[
h(\theta_0) =\frac{r}{\lambdaCPT^{\rm NB}(N,r)}>\frac{r}{\lambda}>0 .
\]
Since \(h(\theta)\) increases from \(h(0)=-1\) to \(h(\theta_0)\),
and then decreases to \(\lim_{\theta\to1^-}h(\theta)=0\), equation
\eqref{eq:NB_theta_critical_equation_U} has exactly two solutions in
\((0,1)\). Denote them by \(\theta_-\) and \(\theta_+\), where
\[
0<\theta_-<\theta_0<\theta_+<1.
\]
As in the proof of Theorem~\ref{thm_ER}, $\theta_-$ is a local minimum of $\UNbody^{\rm NB}(\theta)$, whereas $\theta_+$ is a local maximum and a global maximum on $[\theta_+,1]$. Moreover, $0<\UNbody^{\rm NB}(\theta_+)<1$. Hence, Conditions~\ref{C1}--\ref{C3} are satisfied at the unique point $\theta_c:=\theta_+$. Therefore, we are in scenario~\textup{(B)}. Since $\theta_c$ is the larger of the two roots of~\eqref{eq:NB_theta_critical_equation_U}, we obtain~\eqref{eq:NB_theta_c}. Substituting $\theta_c$ into~\eqref{eq:NB_U} yields~\eqref{eq:NB_I0_c}.

\section{Proof of Theorem~\ref{thm_reg}}
\label{sec_i_f_Ihyper}

Differentiating~\eqref{eq:reg_U}, we obtain
\[
\frac{d\UNbody^{\rm reg}}{d\theta}
=
\frac{1-(1-\theta)^{\frac{1}{N-1}}}{(N-1)\theta^\lambda}
\Bigl((N-1)(\lambda-1)-R(\theta)\Bigr),
\]
where
\[
R(\theta):=
\frac{\theta(1-\theta)^{-\frac{N-2}{N-1}}}{1-(1-\theta)^{\frac{1}{N-1}}}
=
\sum_{j=0}^{N-2}(1-\theta)^{-\frac{j}{N-1}}.
\]
Hence, $R(\theta)$ is strictly increasing on $(0,1)$ from $N-1$ to infinity. We distinguish between the following two cases.

$\bullet$ When $\lambda=2$, then $R(\theta)>N-1$ for $0<\theta<1$. Therefore, $\UNbody^{\rm reg}(\theta)$ is strictly decreasing on $[0,1]$. Since $\rho_0=\rho_1=0$ and Conditions~\ref{C1}--\ref{C3} do not hold at any $\Izero\in(0,1)$, we are in scenario~\textup{(C)} of Theorem~\ref{thm:steady_state_scenarios}. Moreover, by~\eqref{eq:Ifull_max_U},
\[
\Ifull=\UNbody^{\rm reg}(0)
=1-\frac{1}{N-1}
=\frac{N-2}{N-1},
\]
which yields~\eqref{eq:reg_Ifull_2}.

$\bullet$ When $\lambda\geq3$, then $(N-1)(\lambda-1)>N-1$. Hence, there exists a unique $\theta_c\in(0,1)$ such that
\[
R(\theta_c)=(N-1)(\lambda-1),
\]
which yields~\eqref{eq:reg_theta_c}. Since $\UNbody^{\rm reg}(\theta)$ is strictly increasing on $(0,\theta_c)$ and strictly decreasing on $(\theta_c,1)$, $\theta_c$ is its unique global maximum point. Moreover, $0<\UNbody^{\rm reg}(\theta_c)<1$. Hence, Conditions~\ref{C1}--\ref{C3} hold at the unique point $\theta_c$. Since $\rho_0=\rho_1=0$, we are in scenario~\textup{(D)} of Theorem~\ref{thm:steady_state_scenarios}. Therefore, by~\eqref{eq:Ifull_max_U},
\[
\Izero_c=\Ifull=\UNbody^{\rm reg}(\theta_c),
\]
which yields~\eqref{eq:reg_I0_c}.

\section{Proof of Theorem~\ref{thm:comparison_2_regular_random_vs_hyperline_N_body}}

By~\eqref{theta_ODE} and~\eqref{def_F} with $\lambda=2$ and $\Psi(\theta)=\theta^2$,
\[
\frac{d\theta}{dt}=\frac{q}{2}h(\theta),
\]
where
\[
h(\theta):=1-\theta-\bigl(1-(1-\Izero)\theta\bigr)^{N-1}.
\]
Since $h(0)=0$ and $h(1)=-(\Izero)^{N-1}<0$, a standard phase-line argument gives
\[
0<\theta(t;\Izero)<1,\qquad t>0.
\]
We distinguish between the following two cases.

$\bullet$ When $N=2$, then $h(\theta)=-\Izero\theta$. Hence,
\[
\theta(t;\Izero)=e^{-q\Izero t/2}.
\]
Therefore, by~\eqref{eq:f_hypernetwork} with $\Psi(\theta)=\theta^2$,
\[
1-\bigl[I^{2\rm -reg}_{2}\bigr](t)
=(1-\Izero)e^{-q\Izero t}.
\]
This coincides with the corresponding expression for the infinite line~\cite[eq.~(71)]{FibichNordmann2022}, thereby proving~\eqref{equation38} for $N=2$. Taking $t\to\infty$ yields~\eqref{eq701}.

$\bullet$ When $N\geq3$, then
\[
h''(\theta)=-(N-1)(N-2)(1-\Izero)^2
\bigl(1-(1-\Izero)\theta\bigr)^{N-3}<0.
\]
Hence, $h(\theta)$ is strictly concave on $(0,1)$. Therefore, for $0<\theta<1$,
\[
h(\theta)>(1-\theta)h(0)+\theta h(1)=-(\Izero)^{N-1}\theta.
\]
Consequently,
\[
\frac{d\theta}{dt}=\frac{q}{2}h(\theta)>-\frac{q}{2}(\Izero)^{N-1}\theta,\qquad t>0.
\]
Equivalently,
\[
\frac{d}{dt}\left(e^{q(\Izero)^{N-1}t/2}\theta(t;\Izero)\right)>0.
\]
Since $\theta(0;\Izero)=1$, it follows that
\[
\theta(t;\Izero)>e^{-q(\Izero)^{N-1}t/2},\qquad t>0.
\]
Therefore, by~\eqref{eq:f_hypernetwork} with $\Psi(\theta)=\theta^2$,
\[
1-\bigl[I^{2\rm -reg}_{N}\bigr](t)
=(1-\Izero)\theta^2(t)
>(1-\Izero)e^{-q(\Izero)^{N-1}t}.
\]
Moreover, extending the argument of~\cite[Theorem~4]{GadiRestrepoRothmann} from $N=3$ to general $N$ gives
\[
1-\bigl[I^{\rm 1D}_{N}\bigr](t)
=(1-\Izero)e^{-q(\Izero)^{N-1}t}.
\]
Combining these two expressions yields~\eqref{equation38} for $N\geq3$.

Taking $t\to\infty$ in the expression for $\bigl[I^{\rm 1D}_{N}\bigr](t)$ yields~\eqref{eq41_hyperline}. Finally, \eqref{eq40AB} follows from part~(1) of Theorem~\ref{thm_reg}.

\section{Proof of Theorem \ref{thm_large_lambda_asymptotics}}
\label{appendix_thm_large_lambda_asymptotics}
Let $D_\lambda$ denote the hyperdegree of a randomly chosen node.
Since \(\mathbb{E}[D_\lambda]=\lambda\),
Jensen's inequality gives
\begin{equation}
	\label{Jensen_inequality}
	\mu_2
	=
	\mathbb{E}[D_\lambda^2]-\lambda
	\geq
	\lambda^2-\lambda.
\end{equation}
Hence \(\mu_2/\lambda\to\infty\) as \(\lambda\to\infty\).

To locate a maximum of \(\UNbody\) near \(\theta=1\), we substitute
\begin{equation}
	\label{def_epsilon}
	\theta=1-\varepsilon^{N-1},
	\qquad 0<\varepsilon\ll1,
\end{equation}
in \eqref{def_U}, obtaining
\begin{equation}
	\label{eq902}
	\UNbody(1-\varepsilon^{N-1})
	=
	1-\frac{1-\varepsilon}
	{\Psi'(1-\varepsilon^{N-1})/\lambda}.
\end{equation}
Expanding the denominator around $\varepsilon=0$ and using~\eqref{eq:Psi_properties} gives
\begin{equation}
	\label{eq903}
	\frac{\Psi'(1-\varepsilon^{N-1})}{\lambda}
	=
	1-\frac{\mu_2}{\lambda}\varepsilon^{N-1}
	+
	O\!\left(
	\frac{\mu_3}{\lambda}\varepsilon^{2N-2}
	\right),
\end{equation}
where $\mu_3<\infty$ by \eqref{eq:large_lambda_technical_condition}.
The leading contributions to \(\UNbody(1-\varepsilon^{N-1})\) are therefore
\(\varepsilon\) and \(-\frac{\mu_2}{\lambda}\varepsilon^{N-1}\), see~\eqref{eq902} and~\eqref{eq903}.
Balancing these terms suggests the scale
\begin{equation}
	\label{varepsilon_lambda_regime}
	\varepsilon
	=
	O\!\left(
	\left(\frac{\lambda}{\mu_2}\right)^{\frac{1}{N-2}}
	\right),\qquad \lambda\to\infty.
\end{equation}
On the scale \eqref{varepsilon_lambda_regime}, the remainder in
\eqref{eq903} is \(O(\varepsilon^2)\) by
\eqref{eq:large_lambda_technical_condition} and
\eqref{Jensen_inequality}.
Substituting in \eqref{eq902} gives
\begin{equation}
	\label{eq:U_eps_balance}
	\begin{aligned}
		\UNbody(1-\varepsilon^{N-1})
		&=
		1-\frac{1-\varepsilon}
		{1-\frac{\mu_2}{\lambda}\varepsilon^{N-1}
			+O(\varepsilon^2)}
		\\
		&=
		\varepsilon
		-
		\frac{\mu_2}{\lambda}\varepsilon^{N-1}
		+
		o(\varepsilon).
	\end{aligned}
\end{equation}
Similarly, $\Psi''(1-\varepsilon^{N-1})\sim\mu_2$ as $\lambda\to\infty$. Since $0\leq\Psi'''(\theta)\leq\mu_3$ and $\mu_3/\lambda=O((\mu_2/\lambda)^2)$, the preceding estimates hold uniformly for $0<\varepsilon\leq(\lambda/\mu_2)^{1/(N-2)}$. Differentiating~\eqref{eq902} and using these bounds gives, uniformly on this interval,
\[
\begin{aligned}
	\frac{d}{d\varepsilon}
	\UNbody(1-\varepsilon^{N-1})
	&=
	1-(N-1)\frac{\mu_2}{\lambda}\varepsilon^{N-2}
	+o(1),
	\\
	\frac{d^2}{d\varepsilon^2}
	\UNbody(1-\varepsilon^{N-1})
	&\sim
	-(N-1)(N-2)\frac{\mu_2}{\lambda}\varepsilon^{N-3}
	<0.
\end{aligned}
\]
For all sufficiently large $\lambda$, the first derivative equals one at $\varepsilon=0$ and is negative at $\varepsilon=(\lambda/\mu_2)^{1/(N-2)}$, while the second derivative is negative between them. Thus, the function $\UNbody(1-\varepsilon^{N-1})$ has a unique
maximum in this interval, at
\[
\varepsilon_c
\sim
\left(
\frac{\lambda}{(N-1)\mu_2}
\right)^{\frac{1}{N-2}},\qquad \lambda\to\infty.
\]
Returning to \(\theta\), we obtain
\[
1-\theta_c
=
\varepsilon_c^{N-1}
\sim
\left(
\frac{\lambda}{(N-1)\mu_2}
\right)^{\frac{N-1}{N-2}},\qquad \lambda\to\infty.
\]
Since the curve increases from \(\varepsilon=0\) to
\(\varepsilon=\varepsilon_c\), the point \(\theta_c\) is a strict
local maximum of \(\UNbody\) and its maximum on \([\theta_c,1]\).
Moreover, \(0<\UNbody(\theta_c)<1\).
Conditions~\ref{C1}-\ref{C3} therefore imply a phase
transition at \(\Izero_c=\UNbody(\theta_c)\).

Substituting \(\varepsilon=\varepsilon_c\) in
\eqref{eq:U_eps_balance} gives
\[
\begin{aligned}
	\Izero_c
	&=
	\varepsilon_c
	-
	\frac{\mu_2}{\lambda}\varepsilon_c^{N-1}
	+
	o(\varepsilon_c)
	\sim
	\frac{N-2}{N-1}\varepsilon_c
	\\
	&\sim
	\frac{N-2}
	{(N-1)^{\frac{N-1}{N-2}}}
	\left(\frac{\mu_2}{\lambda}\right)^{-\frac{1}{N-2}},
	\qquad \lambda\to\infty,
\end{aligned}
\]
which proves \eqref{eq:large_nu_I0_c}.

\section{Hypernetworks satisfying Condition~\eqref{eq:large_lambda_technical_condition}}
\label{large_lambda_technical_condition_proof}

For $\lambda$-regular hypernetworks, by~\eqref{reg},
\[
\mu_3^{\rm reg}(\lambda)=\lambda(\lambda-1)(\lambda-2),
\]
and so $\lim_{\lambda\to\infty}\mu_3^{\rm reg}(\lambda)/\lambda^3=1$.

For ER hypernetworks, by~\eqref{ER},
\[
\mu_3^{\rm ER}(\lambda)=\lambda^3,
\]
and so $\mu_3^{\rm ER}(\lambda)/\lambda^3=1$.

For NB hypernetworks with fixed $r>0$, by~\eqref{NB},
\[
\mu_3^{\rm NB}(\lambda)=\frac{(r+1)(r+2)}{r^2}\lambda^3,
\]
and so $\mu_3^{\rm NB}(\lambda)/\lambda^3=\frac{(r+1)(r+2)}{r^2}$.

Thus, Condition~\eqref{eq:large_lambda_technical_condition} holds in all three cases.

	\bibliography{bib.bib}

\begin{thebibliography}{19}%
\makeatletter
\providecommand \@ifxundefined [1]{%
 \@ifx{#1\undefined}
}%
\providecommand \@ifnum [1]{%
 \ifnum #1\expandafter \@firstoftwo
 \else \expandafter \@secondoftwo
 \fi
}%
\providecommand \@ifx [1]{%
 \ifx #1\expandafter \@firstoftwo
 \else \expandafter \@secondoftwo
 \fi
}%
\providecommand \natexlab [1]{#1}%
\providecommand \enquote  [1]{``#1''}%
\providecommand \bibnamefont  [1]{#1}%
\providecommand \bibfnamefont [1]{#1}%
\providecommand \citenamefont [1]{#1}%
\providecommand \href@noop [0]{\@secondoftwo}%
\providecommand \href [0]{\begingroup \@sanitize@url \@href}%
\providecommand \@href[1]{\@@startlink{#1}\@@href}%
\providecommand \@@href[1]{\endgroup#1\@@endlink}%
\providecommand \@sanitize@url [0]{\catcode `\\12\catcode `\$12\catcode
  `\&12\catcode `\#12\catcode `\^12\catcode `\_12\catcode `\%12\relax}%
\providecommand \@@startlink[1]{}%
\providecommand \@@endlink[0]{}%
\providecommand \url  [0]{\begingroup\@sanitize@url \@url }%
\providecommand \@url [1]{\endgroup\@href {#1}{\urlprefix }}%
\providecommand \urlprefix  [0]{URL }%
\providecommand \Eprint [0]{\href }%
\providecommand \doibase [0]{https://doi.org/}%
\providecommand \selectlanguage [0]{\@gobble}%
\providecommand \bibinfo  [0]{\@secondoftwo}%
\providecommand \bibfield  [0]{\@secondoftwo}%
\providecommand \translation [1]{[#1]}%
\providecommand \BibitemOpen [0]{}%
\providecommand \bibitemStop [0]{}%
\providecommand \bibitemNoStop [0]{.\EOS\space}%
\providecommand \EOS [0]{\spacefactor3000\relax}%
\providecommand \BibitemShut  [1]{\csname bibitem#1\endcsname}%
\let\auto@bib@innerbib\@empty
\bibitem [{\citenamefont {Keeling}\ and\ \citenamefont
  {Eames}(2005)}]{keeling2005networks}%
  \BibitemOpen
  \bibfield  {author} {\bibinfo {author} {\bibfnamefont {M.~J.}\ \bibnamefont
  {Keeling}}\ and\ \bibinfo {author} {\bibfnamefont {K.~T.~D.}\ \bibnamefont
  {Eames}},\ }\bibfield  {title} {\bibinfo {title} {Networks and epidemic
  models},\ }\href {https://doi.org/10.1098/rsif.2005.0051} {\bibfield
  {journal} {\bibinfo  {journal} {J. R. Soc. Interface}\ }\textbf {\bibinfo
  {volume} {2}},\ \bibinfo {pages} {295} (\bibinfo {year} {2005})}\BibitemShut
  {NoStop}%
\bibitem [{\citenamefont {Pastor-Satorras}\ and\ \citenamefont
  {Vespignani}(2001)}]{pastor2001epidemic}%
  \BibitemOpen
  \bibfield  {author} {\bibinfo {author} {\bibfnamefont {R.}~\bibnamefont
  {Pastor-Satorras}}\ and\ \bibinfo {author} {\bibfnamefont {A.}~\bibnamefont
  {Vespignani}},\ }\bibfield  {title} {\bibinfo {title} {Epidemic spreading in
  scale-free networks},\ }\href {https://doi.org/10.1103/PhysRevLett.86.3200}
  {\bibfield  {journal} {\bibinfo  {journal} {Phys. Rev. Lett.}\ }\textbf
  {\bibinfo {volume} {86}},\ \bibinfo {pages} {3200} (\bibinfo {year}
  {2001})}\BibitemShut {NoStop}%
\bibitem [{\citenamefont {Battiston}\ \emph {et~al.}(2020)\citenamefont
  {Battiston}, \citenamefont {Cencetti}, \citenamefont {Iacopini},
  \citenamefont {Latora}, \citenamefont {Lucas}, \citenamefont {Patania},
  \citenamefont {Young},\ and\ \citenamefont {Petri}}]{battiston2020networks}%
  \BibitemOpen
  \bibfield  {author} {\bibinfo {author} {\bibfnamefont {F.}~\bibnamefont
  {Battiston}}, \bibinfo {author} {\bibfnamefont {G.}~\bibnamefont {Cencetti}},
  \bibinfo {author} {\bibfnamefont {I.}~\bibnamefont {Iacopini}}, \bibinfo
  {author} {\bibfnamefont {V.}~\bibnamefont {Latora}}, \bibinfo {author}
  {\bibfnamefont {M.}~\bibnamefont {Lucas}}, \bibinfo {author} {\bibfnamefont
  {A.}~\bibnamefont {Patania}}, \bibinfo {author} {\bibfnamefont {J.-G.}\
  \bibnamefont {Young}},\ and\ \bibinfo {author} {\bibfnamefont
  {G.}~\bibnamefont {Petri}},\ }\bibfield  {title} {\bibinfo {title} {Networks
  beyond pairwise interactions: Structure and dynamics},\ }\href
  {https://doi.org/10.1016/j.physrep.2020.05.004} {\bibfield  {journal}
  {\bibinfo  {journal} {Phys. Rep.}\ }\textbf {\bibinfo {volume} {874}},\
  \bibinfo {pages} {1} (\bibinfo {year} {2020})}\BibitemShut {NoStop}%
\bibitem [{\citenamefont {Petri}\ and\ \citenamefont
  {Barrat}(2018)}]{petri2018simplicial}%
  \BibitemOpen
  \bibfield  {author} {\bibinfo {author} {\bibfnamefont {G.}~\bibnamefont
  {Petri}}\ and\ \bibinfo {author} {\bibfnamefont {A.}~\bibnamefont {Barrat}},\
  }\bibfield  {title} {\bibinfo {title} {Simplicial activity driven model},\
  }\href {https://doi.org/10.1103/PhysRevLett.121.228301} {\bibfield  {journal}
  {\bibinfo  {journal} {Phys. Rev. Lett.}\ }\textbf {\bibinfo {volume} {121}},\
  \bibinfo {eid} {228301} (\bibinfo {year} {2018})}\BibitemShut {NoStop}%
\bibitem [{\citenamefont {Bick}\ \emph {et~al.}(2023)\citenamefont {Bick},
  \citenamefont {Gross}, \citenamefont {Harrington},\ and\ \citenamefont
  {Schaub}}]{bick2021higher}%
  \BibitemOpen
  \bibfield  {author} {\bibinfo {author} {\bibfnamefont {C.}~\bibnamefont
  {Bick}}, \bibinfo {author} {\bibfnamefont {E.}~\bibnamefont {Gross}},
  \bibinfo {author} {\bibfnamefont {H.~A.}\ \bibnamefont {Harrington}},\ and\
  \bibinfo {author} {\bibfnamefont {M.~T.}\ \bibnamefont {Schaub}},\ }\bibfield
   {title} {\bibinfo {title} {What are higher-order networks?},\ }\href
  {https://doi.org/10.1137/21M1414024} {\bibfield  {journal} {\bibinfo
  {journal} {SIAM Rev.}\ }\textbf {\bibinfo {volume} {65}},\ \bibinfo {pages}
  {686} (\bibinfo {year} {2023})}\BibitemShut {NoStop}%
\bibitem [{\citenamefont {Pastor-Satorras}\ \emph {et~al.}(2015)\citenamefont
  {Pastor-Satorras}, \citenamefont {Castellano}, \citenamefont {{Van
  Mieghem}},\ and\ \citenamefont {Vespignani}}]{pastor2015epidemic}%
  \BibitemOpen
  \bibfield  {author} {\bibinfo {author} {\bibfnamefont {R.}~\bibnamefont
  {Pastor-Satorras}}, \bibinfo {author} {\bibfnamefont {C.}~\bibnamefont
  {Castellano}}, \bibinfo {author} {\bibfnamefont {P.}~\bibnamefont {{Van
  Mieghem}}},\ and\ \bibinfo {author} {\bibfnamefont {A.}~\bibnamefont
  {Vespignani}},\ }\bibfield  {title} {\bibinfo {title} {Epidemic processes in
  complex networks},\ }\href {https://doi.org/10.1103/RevModPhys.87.925}
  {\bibfield  {journal} {\bibinfo  {journal} {Rev. Mod. Phys.}\ }\textbf
  {\bibinfo {volume} {87}},\ \bibinfo {pages} {925} (\bibinfo {year}
  {2015})}\BibitemShut {NoStop}%
\bibitem [{\citenamefont {Moreno}\ \emph {et~al.}(2002)\citenamefont {Moreno},
  \citenamefont {Pastor-Satorras},\ and\ \citenamefont
  {Vespignani}}]{moreno2002epidemic}%
  \BibitemOpen
  \bibfield  {author} {\bibinfo {author} {\bibfnamefont {Y.}~\bibnamefont
  {Moreno}}, \bibinfo {author} {\bibfnamefont {R.}~\bibnamefont
  {Pastor-Satorras}},\ and\ \bibinfo {author} {\bibfnamefont {A.}~\bibnamefont
  {Vespignani}},\ }\bibfield  {title} {\bibinfo {title} {Epidemic outbreaks in
  complex heterogeneous networks},\ }\href
  {https://doi.org/10.1140/epjb/e20020122} {\bibfield  {journal} {\bibinfo
  {journal} {Eur. Phys. J. B}\ }\textbf {\bibinfo {volume} {26}},\ \bibinfo
  {pages} {521} (\bibinfo {year} {2002})}\BibitemShut {NoStop}%
\bibitem [{\citenamefont {Iacopini}\ \emph {et~al.}(2019)\citenamefont
  {Iacopini}, \citenamefont {Petri}, \citenamefont {Barrat},\ and\
  \citenamefont {Latora}}]{iacopini2019simplicial}%
  \BibitemOpen
  \bibfield  {author} {\bibinfo {author} {\bibfnamefont {I.}~\bibnamefont
  {Iacopini}}, \bibinfo {author} {\bibfnamefont {G.}~\bibnamefont {Petri}},
  \bibinfo {author} {\bibfnamefont {A.}~\bibnamefont {Barrat}},\ and\ \bibinfo
  {author} {\bibfnamefont {V.}~\bibnamefont {Latora}},\ }\bibfield  {title}
  {\bibinfo {title} {Simplicial models of social contagion},\ }\href
  {https://doi.org/10.1038/s41467-019-10431-6} {\bibfield  {journal} {\bibinfo
  {journal} {Nat. Commun.}\ }\textbf {\bibinfo {volume} {10}},\ \bibinfo {eid}
  {2485} (\bibinfo {year} {2019})}\BibitemShut {NoStop}%
\bibitem [{\citenamefont {{Ferraz de Arruda}}\ \emph
  {et~al.}(2020)\citenamefont {{Ferraz de Arruda}}, \citenamefont {Petri},\
  and\ \citenamefont {Moreno}}]{arruda2020social}%
  \BibitemOpen
  \bibfield  {author} {\bibinfo {author} {\bibfnamefont {G.}~\bibnamefont
  {{Ferraz de Arruda}}}, \bibinfo {author} {\bibfnamefont {G.}~\bibnamefont
  {Petri}},\ and\ \bibinfo {author} {\bibfnamefont {Y.}~\bibnamefont
  {Moreno}},\ }\bibfield  {title} {\bibinfo {title} {Social contagion models on
  hypergraphs},\ }\href {https://doi.org/10.1103/PhysRevResearch.2.023032}
  {\bibfield  {journal} {\bibinfo  {journal} {Phys. Rev. Research}\ }\textbf
  {\bibinfo {volume} {2}},\ \bibinfo {eid} {023032} (\bibinfo {year}
  {2020})}\BibitemShut {NoStop}%
\bibitem [{\citenamefont {Kim}\ and\ \citenamefont
  {Goh}(2024)}]{PhysRevLett.132.087401}%
  \BibitemOpen
  \bibfield  {author} {\bibinfo {author} {\bibfnamefont {J.-H.}\ \bibnamefont
  {Kim}}\ and\ \bibinfo {author} {\bibfnamefont {K.-I.}\ \bibnamefont {Goh}},\
  }\bibfield  {title} {\bibinfo {title} {Higher-order components dictate
  higher-order contagion dynamics in hypergraphs},\ }\href
  {https://doi.org/10.1103/PhysRevLett.132.087401} {\bibfield  {journal}
  {\bibinfo  {journal} {Phys. Rev. Lett.}\ }\textbf {\bibinfo {volume} {132}},\
  \bibinfo {eid} {087401} (\bibinfo {year} {2024})}\BibitemShut {NoStop}%
\bibitem [{\citenamefont {Fibich}\ \emph {et~al.}(2026)\citenamefont {Fibich},
  \citenamefont {Rothmann},\ and\ \citenamefont
  {Warman}}]{Fibich2026UnidirectionalSpreading}%
  \BibitemOpen
  \bibfield  {author} {\bibinfo {author} {\bibfnamefont {G.}~\bibnamefont
  {Fibich}}, \bibinfo {author} {\bibfnamefont {G.}~\bibnamefont {Rothmann}},\
  and\ \bibinfo {author} {\bibfnamefont {Y.}~\bibnamefont {Warman}},\
  }\href@noop {} {\bibinfo {title} {Unidirectional spreading on random
  networks}} (\bibinfo {year} {2026}),\ \Eprint
  {https://arxiv.org/abs/2612.16774} {arXiv:2612.16774 [Math. Oper. Res. (to be
  published)]} \BibitemShut {NoStop}%
\bibitem [{\citenamefont {Fibich}\ and\ \citenamefont
  {Rothmann}(2025)}]{GadiGuyPaper}%
  \BibitemOpen
  \bibfield  {author} {\bibinfo {author} {\bibfnamefont {G.}~\bibnamefont
  {Fibich}}\ and\ \bibinfo {author} {\bibfnamefont {G.}~\bibnamefont
  {Rothmann}},\ }\bibfield  {title} {\bibinfo {title} {Phase transition in the
  susceptible-infected model on hypernetworks},\ }\href
  {https://doi.org/10.1103/hylh-tzkk} {\bibfield  {journal} {\bibinfo
  {journal} {Phys. Rev. E}\ }\textbf {\bibinfo {volume} {112}},\ \bibinfo {eid}
  {L012302} (\bibinfo {year} {2025})}\BibitemShut {NoStop}%
\bibitem [{\citenamefont {{Ferraz de Arruda}}\ \emph
  {et~al.}(2024)\citenamefont {{Ferraz de Arruda}}, \citenamefont {Aleta},\
  and\ \citenamefont {Moreno}}]{RWArrudaAletaMoreno2024}%
  \BibitemOpen
  \bibfield  {author} {\bibinfo {author} {\bibfnamefont {G.}~\bibnamefont
  {{Ferraz de Arruda}}}, \bibinfo {author} {\bibfnamefont {A.}~\bibnamefont
  {Aleta}},\ and\ \bibinfo {author} {\bibfnamefont {Y.}~\bibnamefont
  {Moreno}},\ }\bibfield  {title} {\bibinfo {title} {Contagion dynamics on
  higher-order networks},\ }\href {https://doi.org/10.1038/s42254-024-00733-0}
  {\bibfield  {journal} {\bibinfo  {journal} {Nat. Rev. Phys.}\ }\textbf
  {\bibinfo {volume} {6}},\ \bibinfo {pages} {468} (\bibinfo {year}
  {2024})}\BibitemShut {NoStop}%
\bibitem [{\citenamefont {St-Onge}\ \emph {et~al.}(2022)\citenamefont
  {St-Onge}, \citenamefont {Iacopini}, \citenamefont {Latora}, \citenamefont
  {Barrat}, \citenamefont {Petri}, \citenamefont {Allard},\ and\ \citenamefont
  {H{\'e}bert-Dufresne}}]{RWStOnge2022}%
  \BibitemOpen
  \bibfield  {author} {\bibinfo {author} {\bibfnamefont {G.}~\bibnamefont
  {St-Onge}}, \bibinfo {author} {\bibfnamefont {I.}~\bibnamefont {Iacopini}},
  \bibinfo {author} {\bibfnamefont {V.}~\bibnamefont {Latora}}, \bibinfo
  {author} {\bibfnamefont {A.}~\bibnamefont {Barrat}}, \bibinfo {author}
  {\bibfnamefont {G.}~\bibnamefont {Petri}}, \bibinfo {author} {\bibfnamefont
  {A.}~\bibnamefont {Allard}},\ and\ \bibinfo {author} {\bibfnamefont
  {L.}~\bibnamefont {H{\'e}bert-Dufresne}},\ }\bibfield  {title} {\bibinfo
  {title} {Influential groups for seeding and sustaining nonlinear contagion in
  heterogeneous hypergraphs},\ }\href
  {https://doi.org/10.1038/s42005-021-00788-w} {\bibfield  {journal} {\bibinfo
  {journal} {Commun. Phys.}\ }\textbf {\bibinfo {volume} {5}},\ \bibinfo {eid}
  {25} (\bibinfo {year} {2022})}\BibitemShut {NoStop}%
\bibitem [{\citenamefont {Malizia}\ \emph {et~al.}(2025)\citenamefont
  {Malizia}, \citenamefont {Guzm{\'a}n}, \citenamefont {Iacopini},\ and\
  \citenamefont {Kiss}}]{RWMalizia2025}%
  \BibitemOpen
  \bibfield  {author} {\bibinfo {author} {\bibfnamefont {F.}~\bibnamefont
  {Malizia}}, \bibinfo {author} {\bibfnamefont {A.}~\bibnamefont {Guzm{\'a}n}},
  \bibinfo {author} {\bibfnamefont {I.}~\bibnamefont {Iacopini}},\ and\
  \bibinfo {author} {\bibfnamefont {I.~Z.}\ \bibnamefont {Kiss}},\ }\bibfield
  {title} {\bibinfo {title} {Disentangling the role of heterogeneity and
  hyperedge overlap in explosive contagion on higher-order networks},\ }\href
  {https://doi.org/10.1103/z3d5-94zb} {\bibfield  {journal} {\bibinfo
  {journal} {Phys. Rev. Lett.}\ }\textbf {\bibinfo {volume} {135}},\ \bibinfo
  {eid} {207401} (\bibinfo {year} {2025})}\BibitemShut {NoStop}%
\bibitem [{\citenamefont {Chodrow}(2020)}]{Chodrow2020}%
  \BibitemOpen
  \bibfield  {author} {\bibinfo {author} {\bibfnamefont {P.~S.}\ \bibnamefont
  {Chodrow}},\ }\bibfield  {title} {\bibinfo {title} {Configuration models of
  random hypergraphs},\ }\href {https://doi.org/10.1093/comnet/cnaa018}
  {\bibfield  {journal} {\bibinfo  {journal} {J. Complex Netw.}\ }\textbf
  {\bibinfo {volume} {8}},\ \bibinfo {eid} {cnaa018} (\bibinfo {year}
  {2020})}\BibitemShut {NoStop}%
\bibitem [{\citenamefont {Newman}\ \emph {et~al.}(2001)\citenamefont {Newman},
  \citenamefont {Strogatz},\ and\ \citenamefont
  {Watts}}]{NewmanStrogatzWatts2001}%
  \BibitemOpen
  \bibfield  {author} {\bibinfo {author} {\bibfnamefont {M.~E.~J.}\
  \bibnamefont {Newman}}, \bibinfo {author} {\bibfnamefont {S.~H.}\
  \bibnamefont {Strogatz}},\ and\ \bibinfo {author} {\bibfnamefont {D.~J.}\
  \bibnamefont {Watts}},\ }\bibfield  {title} {\bibinfo {title} {Random graphs
  with arbitrary degree distributions and their applications},\ }\href
  {https://doi.org/10.1103/PhysRevE.64.026118} {\bibfield  {journal} {\bibinfo
  {journal} {Phys. Rev. E}\ }\textbf {\bibinfo {volume} {64}},\ \bibinfo {eid}
  {026118} (\bibinfo {year} {2001})}\BibitemShut {NoStop}%
\bibitem [{\citenamefont {Fibich}\ and\ \citenamefont
  {Nordmann}(2022)}]{FibichNordmann2022}%
  \BibitemOpen
  \bibfield  {author} {\bibinfo {author} {\bibfnamefont {G.}~\bibnamefont
  {Fibich}}\ and\ \bibinfo {author} {\bibfnamefont {S.}~\bibnamefont
  {Nordmann}},\ }\bibfield  {title} {\bibinfo {title} {Exact description of
  {SIR-Bass} epidemics on {1D} lattices},\ }\href
  {https://doi.org/10.3934/dcds.2021126} {\bibfield  {journal} {\bibinfo
  {journal} {Discrete Contin. Dyn. Syst.}\ }\textbf {\bibinfo {volume} {42}},\
  \bibinfo {pages} {505} (\bibinfo {year} {2022})}\BibitemShut {NoStop}%
\bibitem [{\citenamefont {Fibich}\ \emph {et~al.}(2024)\citenamefont {Fibich},
  \citenamefont {Restrepo},\ and\ \citenamefont
  {Rothmann}}]{GadiRestrepoRothmann}%
  \BibitemOpen
  \bibfield  {author} {\bibinfo {author} {\bibfnamefont {G.}~\bibnamefont
  {Fibich}}, \bibinfo {author} {\bibfnamefont {J.~G.}\ \bibnamefont
  {Restrepo}},\ and\ \bibinfo {author} {\bibfnamefont {G.}~\bibnamefont
  {Rothmann}},\ }\bibfield  {title} {\bibinfo {title} {Explicit solutions of
  the {Bass} and susceptible-infected models on hypernetworks},\ }\href
  {https://doi.org/10.1103/PhysRevE.110.054306} {\bibfield  {journal} {\bibinfo
   {journal} {Phys. Rev. E}\ }\textbf {\bibinfo {volume} {110}},\ \bibinfo
  {eid} {054306} (\bibinfo {year} {2024})}\BibitemShut {NoStop}%
\end{thebibliography}%
	
\end{document}